\documentclass[aps,prl,twocolumn,superscriptaddress,longbibliography,floatfix]{revtex4-2}
\usepackage{amsmath,amssymb,amsfonts}
\usepackage{amsthm}
\newtheorem{theorem}{Theorem}
\newtheorem*{theoremstar}{Theorem}
\newtheorem{lemma}{Lemma}
\newtheorem{proposition}{Proposition}
\newtheorem{corollary}{Corollary}
\usepackage{graphicx}
\usepackage{booktabs}
\usepackage[colorlinks=true,citecolor=blue,linkcolor=blue,urlcolor=blue,filecolor=blue]{hyperref}
\graphicspath{{./}{figures/}}

\begin{document}

\title{The Emergence of Quantum Error Correction from First-Order Protection of Bell Nonlocality}

\author{Hing Man Mavis Tsui}
\affiliation{School of Computing and Data Science, The University of Hong Kong, Pokfulam Road, Hong Kong}
\author{Yihan Huang}
\affiliation{School of Computing and Data Science, The University of Hong Kong, Pokfulam Road, Hong Kong}
\author{Ravishankar Ramanathan}
\affiliation{School of Computing and Data Science, The University of Hong Kong, Pokfulam Road, Hong Kong}
\email{ravi@cs.hku.hk}

\begin{abstract}
A Bell experiment returns only classical outcomes, while quantum error correction preserves an entire quantum state. The natural question arises whether quantum nonlocal correlations can be protected using fewer resources than full error correction. Here we offer two complementary answers. First, we show that whenever a maximal Bell score self-tests a pure entangled state, preventing the score from decreasing linearly with the strength of weak local noise requires quantum error correction. This holds for any number of parties, inputs and outputs in the Bell experiment. Specifically, even when no encoding is assumed in advance, first-order protection of the maximal Bell score is possible if and only if the shared state already contains the target entangled state encoded in a way that allows the leading local errors to be corrected. Under independent depolarising noise, this implies that five physical qubits per laboratory are necessary and sufficient to prevent a maximal CHSH violation from decreasing linearly with the noise strength. Second, we show that at finite noise, recovery to a logical qubit alone need not achieve the highest Bell score. For independent phase flips on one side of a CHSH experiment, every additional physical qubit improves the highest score. Increasing the number of noisy qubits from any odd number to the next even one cuts the leading-order CHSH loss by 41.4\%, even though it improves neither the optimal entanglement fidelity nor the worst-case memory error. The advantage comes from keeping classical information about the errors, rather than discarding it, and adapting the Bell measurement accordingly.
\end{abstract}

\maketitle

\section{Introduction}
A Bell experiment returns classical answers to measurement questions posed in separated laboratories. Those answers can violate a Bell inequality (the phenomenon of quantum nonlocality), yet once they are recorded no unknown quantum state needs to be handed back intact. Quantum error correction, by contrast, stores a logical quantum system so that every state of that system can be recovered after noise.
Since the Bell score depends only on correlations between measurement outcomes, one might wonder whether protecting those correlations can be cheaper than preserving the underlying quantum information. The central question we investigate in this work is therefore:

\textit{Does preserving an optimal Bell score require preserving quantum information, or can protecting the measured correlations be cheaper?}

The distinction matters whenever quantum nonlocal correlations must survive decoherence in memories or channels. Such correlations can certify entanglement, randomness or a secret key without a detailed device model (termed device-independent quantum information processing
\cite{Acin2009,Pironio2010,Ramanathan2016PRL,
Brandao2016NatComm,Zhao2023TiltedHardy,Liu2024AlmostQuantum,
RamanathanLiuPironio2026}), so preserving the relevant correlations is the operational goal.

Our first result is that protecting a maximal Bell score can nevertheless force a recovery structure.
When the maximum identifies a pure entangled state (self-testing~\cite{McKague2012,Supic2020}) and the loss of that maximum is negligible compared with the strength of weak local noise, we show that the shared physical state must contain the self-tested target in a quantum subsystem that corrects the leading local irreversible errors. Our result is fully general: it applies to any self-testing Bell experiment, irrespective of the number of parties, inputs, and outputs. Furthermore, this shared state need not have been prepared by a known encoding; it may be mixed and may contain entanglement beyond the target. Protecting the measured correlations nevertheless forces a recovery that works for every state of the identified logical system.

Earlier work either started with a quantum error-correcting code to protect Bell violations and entanglement~\cite{WPB08,ChenYuOh2009,Cai2023,Morea2023,LiuLeung2025,Zhang2026,Scala2026}, or used Bell correlations to certify a pre-specified code or quantum memory~\cite{Kuo2024,Froes2026,Sekatski2023}. Likewise, the algebraic conditions for correcting errors, including in quantum subsystems and for weak noise, are well established once a code is given~\cite{KnillLaflamme1997,Beny2007,Beny2007b,Beny2011}. Here we reverse this logic: without assuming any code in advance, we show that protecting a single Bell score against weak noise forces an error-correcting subsystem to exist.

As a concrete consequence, we show that under independent depolarising noise (each physical qubit replaced by the maximally mixed state with probability $p$), five physical qubits in each noisy laboratory are necessary and sufficient to eliminate the linear loss from the maximal score in a Clauser-Horne-Shimony-Holt (CHSH) experiment \cite{CHSH1969}. More generally, the order in the noise strength to which the score can be protected is determined by the error-correcting power of the best quantum code on the available qubits. These resource bounds hold even when the laboratories may share any entangled state before the noise and perform arbitrary joint measurements across all of their local qubits afterwards.

We then turn to a related complementary question:
\textit{Given that protecting a Bell maximum against weak noise requires quantum error correction, does optimal recovery to a single logical qubit also achieve the highest Bell score in the practical, finite noise regime?}

At finite noise, the answer is no, and we prove this analytically. Specifically, for independent phase errors on one side of a CHSH experiment, we determine the maximum score over all shared states and measurements, and show that every additional physical qubit improves it. In particular, two qubits outperform one in the Bell experiment, even though a second qubit improves neither how well a recovered qubit stays entangled with a reference nor the optimal worst case recovery error. The advantage comes not from better state recovery, but from a party keeping classical information about the errors rather than discarding it, and adapting the Bell measurement accordingly.



\section{Protecting a Bell maximum at first order forces error correction} 
Consider a Bell experiment with $n$ separated laboratories, indexed by $X \in \{1,\dots,n\}$. Each laboratory $X$ chooses one of $m$ measurement settings $s_X$ and obtains one of $k$ outcomes $o_X$. Writing $\mathbf{s}=(s_1,\dots,s_n)$ and $\mathbf{o}=(o_1,\dots,o_n)$, a quantum strategy consists of a shared state $\sigma$ on $\bigotimes_{X=1}^n \mathcal{H}_X$ (where $\mathcal{H}_X$ denotes the Hilbert space of the system in the $X$-th laboratory) and local measurements (POVMs) $\{M^{(X)}_{o_X\vert{}s_X}\}$, which produce the conditional probabilities $$P(\mathbf{o}\mid\mathbf{s}) = \operatorname{Tr}\!\left[\sigma \bigotimes_{X=1}^n M^{(X)}_{o_X\vert{}s_X}\right].$$ A Bell functional assigns a real score $I(P) = \sum_{\mathbf{o},\mathbf{s}} c_{\mathbf{o},\mathbf{s}} P(\mathbf{o}\mid\mathbf{s})$ to these probabilities. We write $\beta_Q$ for the largest score allowed by quantum theory, assuming it is attained. For the CHSH inequality ($n=m=k=2$) \cite{CHSH1969}, the maximum is $\beta_Q = 2\sqrt{2}$, and attaining this maximum uniquely identifies a maximally entangled pair of qubits. Other examples of self-testing inequalities include the nontrivial self-testing regime of the tilted CHSH inequalities and the Magic Square game, whose perfect strategy identifies two maximally entangled qubit pairs~\cite{Bamps2015,Wu2016}.

Our first result rests on three assumptions.

\noindent\textbf{A1. Self-testing of a pure target.} The Bell functional has quantum maximum $\beta_Q$, attained by a pure target entangled state $\vert{}\phi\rangle$ and local measurements. Every quantum strategy attaining $\beta_Q$ admits local isometries that extract $\vert{}\phi\rangle$ (tensored with an auxiliary state), and each reduced state of $\vert{}\phi\rangle$ has full rank on its logical space.

\noindent\textbf{A2. Fixed finite-dimensional shared state.} Before the noise acts, the $n$ laboratories share a fixed finite-dimensional state $\rho$ on $\bigotimes_{X=1}^n \mathcal{H}_X$. This state may be mixed and may contain entanglement beyond the target; no encoding is assumed in advance, and neither $\rho$ nor the local dimensions depend on the noise parameter $t$.

\noindent\textbf{A3. Weak local noise with a controlled remainder.} Before the measurements, the shared state $\rho$ undergoes a noise process parameterised by a small strength $t \ge 0$, such as short-time Markovian open-system evolution of duration $t$~\cite{Gorini1976,Lindblad1976} or a discrete noise channel with error probability $t$. The resulting noisy state $\rho_t$ admits the first-order expansion\begin{equation}\rho_t = \rho + t\left(A\rho + \rho A^\dagger + \sum_{X,a} L_{X,a}\rho L_{X,a}^\dagger\right) + R_t,\label{eq:propdrift}\end{equation}with trace-norm remainder $\Vert{}R_t\Vert{}_1 = o(t)$. Here $X$ labels the laboratories, and for each $X$, the index $a$ runs over a finite set of operators $L_{X,a}$ acting nontrivially only on $\mathcal{H}_X$, which describe the leading irreversible local errors (jump operators). The operator $A$ collects the remaining first-order evolution, such as the Hamiltonian and no-jump terms $-iH - \frac{1}{2}\sum_{X,a} L_{X,a}^\dagger L_{X,a}$ in a Lindblad generator. After the noise acts, each laboratory may apply any local recovery and Bell measurement, using fresh local ancillas and strategies that may depend on $t$. The laboratories cannot communicate, receive no external record of which errors occurred, and cannot postselect: every trial contributes to the Bell score.

Let $\Delta_{\mathrm{opt}}(t)$ denote the optimal score deficit of $\rho_t$, defined as the difference between $\beta_Q$ and the maximum Bell score obtainable from $\rho_t$ over all allowed local recoveries and measurements. Since any local recovery channel and fresh ancilla can be absorbed into the local measurements, the optimal score deficit of $\rho_t$ is
\begin{equation}
\Delta_{\mathrm{opt}}(t) = \beta_Q - \max_{\{M^{(X)}_{o_X\vert{}s_X}\}} \sum_{\mathbf{o},\mathbf{s}} c_{\mathbf{o},\mathbf{s}} \operatorname{Tr}\left[\rho_t \bigotimes_{X=1}^n M^{(X)}_{o_X|s_X}\right],
\label{eq:deficit}
\end{equation}
where the maximum is taken over all local POVMs $\{M^{(X)}_{o_X\vert{}s_X}\}$ on $\mathcal{H}_X$ (which is attained, since each $\mathcal{H}_X$ is finite-dimensional). 

We say that the shared state is protected to first order if $\Delta_{\mathrm{opt}}(t) = o(t)$ as $t \to 0$, meaning that the leading linear degradation in the noise strength vanishes. Our first main result characterises exactly when this holds. Let $\mathbb{C}^{K_X}$ denote the support of the reduced state of $\vert{}\phi\rangle$ in laboratory $X$.

\begin{theorem}[First-order protection and subsystem correction]\label{thm:protection}
Under assumptions A1--A3, $\Delta_{\mathrm{opt}}(t)=o(t)$ if and only if there exist finite-dimensional auxiliary spaces $G_X$, a state $\sigma$ on $\bigotimes_X G_X$ whose marginals $\sigma_X$ have full rank on $G_X$, and local isometries $V_X:\mathbb{C}^{K_X}\otimes G_X\to\mathcal{H}_X$ such that
\begin{equation}\rho = \left(\bigotimes_X V_X\right) \left(|\phi\rangle\langle\phi|\otimes\sigma\right) \left(\bigotimes_X V_X\right)^\dagger\label{eq:targetsubsystem}
\end{equation}
and
\begin{equation}
V_X^\dagger E^\dagger F V_X = I_{K_X}\otimes g^X_{EF}\label{eq:propsubKL}
\end{equation}
for every laboratory $X$ and all $E,F\in\{I\}\cup\{L_{X,a}\}_a$, where each $g^X_{EF}$ is an operator on $G_X$. Moreover, when these conditions hold, $t$-independent local recovery channels and Bell measurements achieve $\Delta_{\mathrm{opt}}(t) = O(\Vert{}R_t\Vert{}_1)$.
\end{theorem}
Equation~\eqref{eq:targetsubsystem} states that $\rho$ already encodes $\vert{}\phi\rangle$ under the local isometries $V_X$, tensored with an auxiliary state $\sigma$ that may be mixed and entangled across laboratories. Equation~\eqref{eq:propsubKL} is the subsystem Knill--Laflamme condition~\cite{KnillLaflamme1997,Beny2007}: the error overlaps depend only on the auxiliary space $G_X$, ensuring that a single local recovery reverses the leading errors on the logical subsystem without needing to restore $\sigma$.

More quantitatively, whenever $\rho$ attains $\beta_Q$, the optimal deficit expands as $\Delta_{\mathrm{opt}}(t)=\kappa t+o(t)$, where$$\kappa = \min_{B} \sum_{X,a} \operatorname{Tr}\left[(\beta_Q I - B)\, L_{X,a}\rho L_{X,a}^\dagger\right],$$ with the minimum taken over all local Bell operators $B = \sum_{\mathbf{o},\mathbf{s}} c_{\mathbf{o},\mathbf{s}} \bigotimes_X M^{(X)}_{o_X\vert{}s_X}$ attaining $\operatorname{Tr}(B\rho) = \beta_Q$. Consequently, either the subsystem conditions~\eqref{eq:propsubKL} hold or a strictly positive linear loss ($\kappa>0$) is unavoidable (Appendix~A). Note that Eq.~\eqref{eq:propsubKL} constrains only the leading irreversible local errors $L_{X,a}$, not the full first-order generator; Appendix~A details this qualification.

\begin{figure*}
\centering
\includegraphics[width=0.75\textwidth]{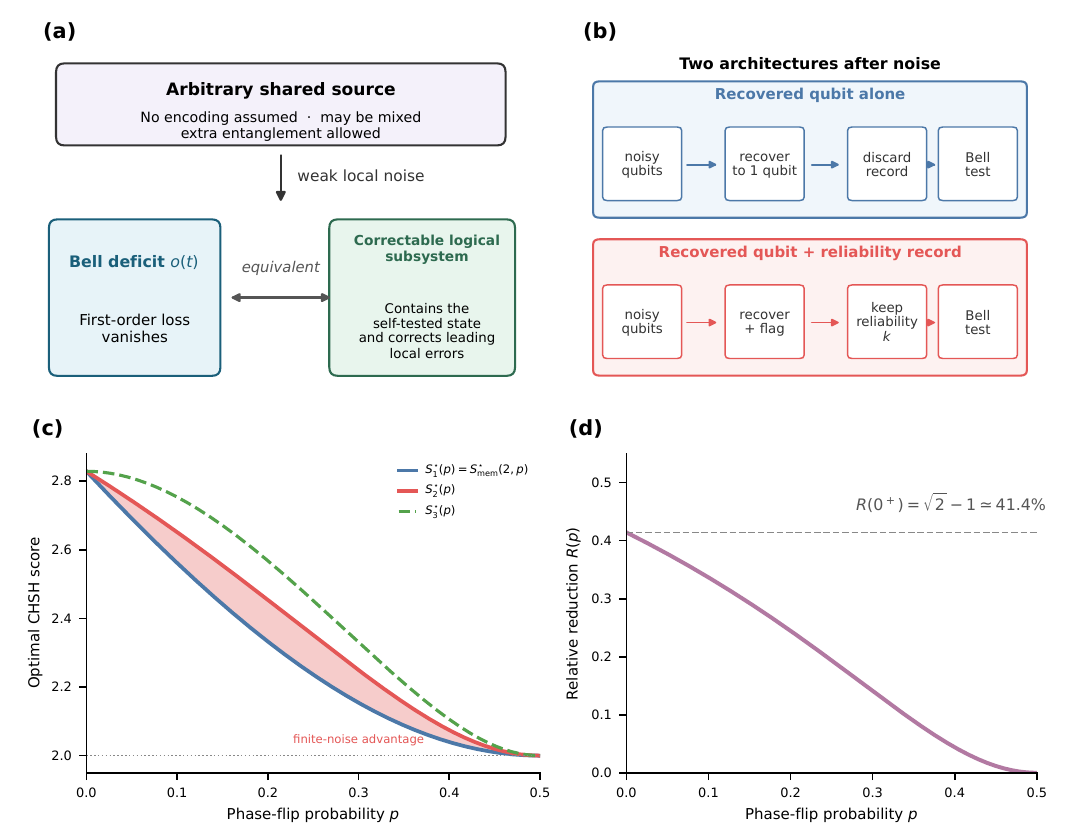}
\caption{\label{fig:overview}
(a)~Eliminating the linear loss of a self-testing Bell maximum is equivalent to the source containing the self-tested state in a logical subsystem that corrects the leading local irreversible errors.
(b)~Recovery to a qubit alone versus recovery to a qubit and a classical reliability record. The Bell input arrives after recovery.
(c)~Exact one-sided CHSH optima under independent phase flips. The shaded region shows the advantage of retaining the reliability record at two physical qubits.
(d)~Relative reduction of the Bell deficit,
$R(p)=1-(2\sqrt2-S_2^\star(p))/
(2\sqrt2-S_{\mathrm{mem}}^\star(2,p))$,
with $R(0^+)=\sqrt2-1\simeq41.4\%$.}
\end{figure*}

The mechanism behind Theorem~\ref{thm:protection} is a simple and direct observation (see Appendix~A for the proof). Because $\beta_Q I - B \succeq 0$ for every local Bell operator $B$, vanishing linear loss ($\kappa = 0$) forces a single Bell strategy to attain $\beta_Q$ simultaneously on $\rho$ and on every nonzero jump branch $L_{X,a}\rho L_{X,a}^\dagger$. By self-testing, this common strategy defines one family of local extraction maps that recovers $\vert{}\phi\rangle$ from $\rho$ and from each error branch alike. Because $L_{X,a}$ acts only on laboratory $X$ yet leaves the extracted pure state $\vert{}\phi\rangle$ unchanged, and $\vert{}\phi\rangle$ has full local rank on $\mathbb{C}^{K_X}$, the extracted action of $L_{X,a}$ must factor as the identity $I_{K_X}$ on the logical space and can act nontrivially only on the auxiliary space $G_X$. Comparing pairs of error branches then yields Eq.~\eqref{eq:propsubKL}. Conversely, when Eq.~\eqref{eq:propsubKL} holds, fixed local recoveries followed by the ideal Bell measurements yield a Bell deficit $O(\Vert{}R_t\Vert{}_1)$. Figure~\ref{fig:overview}(a) summarises this equivalence, while panels (b)--(d) illustrate the finite-noise architectures and scores analysed below.

\textit{Higher-order protection and coding bounds.---} For independent stochastic noise, Theorem~\ref{thm:protection} extends to every fixed order in the error probability $p$: achieving $\Delta_{\mathrm{opt}}(p)=o(p^r)$ forces a single Bell strategy to attain $\beta_Q$ on every error branch of weight at most $r$, which in turn forces correction of all such local errors (Appendix~B). Specifically, we have the following corollary. 

\begin{corollary}[Protection to every fixed order]\label{cor:allorders} Assume A1 and A2, and let the physical qubits undergo either independent phase-flip noise of probability $p$ or independent Pauli noise in which each non-identity Pauli occurs with probability $\Theta(p)$. For every fixed integer $r\ge 1$, $\Delta_{\mathrm{opt}}(p)=o(p^r)$ if and only if Eqs.~\eqref{eq:targetsubsystem} and \eqref{eq:propsubKL} hold in every laboratory $X$ for all local phase-flip (respectively, Pauli) operators $E,F$ on $\mathcal{H}_X$ of weight at most $r$. In that case, $p$-independent local recovery channels and Bell measurements achieve $\Delta_{\mathrm{opt}}(p)=O(p^{r+1})$.
\end{corollary}
Moreover, as shown in Appendix~B, if A2 is relaxed to allow a $p$-dependent shared state $\rho(p)$ on fixed local dimensions, the same correction conditions hold for every limit point under the assumed protection scaling; consequently, the resource bounds remain unchanged.\\

\textit{Five-qubit threshold under depolarising noise.---} Theorem~\ref{thm:protection} and Corollary~\ref{cor:allorders} translate directly into physical-qubit bounds for concrete noise models in Bell tests central to device-independent applications, beginning with the CHSH inequality ($K_A = K_B = 2$). Suppose each of the two laboratories in a CHSH experiment holds $n$ physical qubits, all subject to independent single-qubit depolarising noise,
\begin{equation}
\begin{aligned}
\mathcal{D}_p(\tau)
&=(1-p)\tau+p\frac{I}{2}\\
&=\left(1-\frac{3p}{4}\right)\tau+\frac{p}{4}\left(X\tau X+Y\tau Y+Z\tau Z\right).
\end{aligned}
\label{eq:depolarising}
\end{equation}
Because every single-qubit Pauli error occurs with probability $p/4$ (first order in $p$), eliminating linear loss requires a local subsystem code correcting all weight-one Pauli errors in each laboratory. Define the optimal CHSH score on $n$ noisy physical qubits per laboratory as
\begin{equation}
S_{n,\mathrm{dep}}^\star(p) = \max_{\rho, A_x, B_y} \operatorname{Tr}\left[\left((\mathcal{D}_p^{\otimes n} \otimes \mathcal{D}_p^{\otimes n})(\rho) \right) B_{\mathrm{CHSH}}\right],\label{eq:Sndep}
\end{equation}
where $B_{\mathrm{CHSH}} = A_0 \otimes (B_0 + B_1) + A_1 \otimes (B_0 - B_1)$, and the maximum is taken over all states $\rho$ on $(\mathbb{C}^2)^{\otimes n} \otimes (\mathbb{C}^2)^{\otimes n}$ and all Hermitian operators $-I \preceq A_x, B_y \preceq I$ ($x,y \in \{0,1\}$) on $(\mathbb{C}^2)^{\otimes n}$.

\begin{theorem}[Five-qubit threshold]
\label{thm:five}
Under independent depolarising noise~\eqref{eq:depolarising}, the optimal CHSH deficit satisfies $2\sqrt{2}-S_{n,\mathrm{dep}}^\star(p)=o(p)$ (equivalently, $O(p^2)$) if and only if $n\ge 5$. In particular, five physical qubits per laboratory are necessary and sufficient, with sufficiency attained by the five-qubit code~\cite{Laflamme1996,Bennett1996QECC}.
\end{theorem}
Note that Theorem~\ref{thm:five} characterises a code-capacity (storage or transmission) noise model, in which independent depolarising errors act on the physical qubits while state preparation, local recovery, and measurements are ideal. In a circuit-level fault-tolerant setting—where encoding, syndrome extraction, and measurement gates are themselves noisy—suppressing the deficit to $O(p^2)$ requires fault-tolerant gadgets and additional ancilla qubits. Five physical qubits per laboratory is therefore a strict minimum imposed by the noise channel alone, even under perfect local control.

Eliminating the linear loss requires each noisy laboratory to host a logical qubit that corrects every single-qubit Pauli error. Restricting the auxiliary space $G_X$ to any fixed pure state $\vert{}g\rangle \in G_X$ reduces this subsystem encoding to a standard subspace code—a two-dimensional logical subspace of $(\mathbb{C}^2)^{\otimes n}$—that still corrects all single-qubit errors (Appendix~B). A code's distance $d$ is the minimum number of physical qubits an operator must act on to cause an undetectable logical error; correcting all errors of weight up to $r$ requires $d \ge 2r+1$, so single-qubit correction demands $d \ge 3$. For a code encoding one logical qubit, the quantum Singleton bound $n - 1 \ge 2(d-1)$ then forces $n \ge 5$ physical qubits~\cite{KnillLaflamme1997,Grassl2022}.

Quantum code-size bounds thus govern a purely classical Bell score: even with arbitrary state preparation and collective measurements, and without ever demanding a preserved quantum state as an output, the same physical-qubit minima apply. Applying Corollary~\ref{cor:allorders} fixes the optimal scaling exponent for every $n$. Let $d_{\max}(n)$ denote the largest distance achievable by any $n$-qubit code encoding one logical qubit (including degenerate, nonadditive, and subsystem codes), so that $r_{\max}(n) = \lfloor (d_{\max}(n)-1)/2 \rfloor$ is the maximum error weight correctable by an $n$-qubit code. Under independent depolarising noise~\eqref{eq:depolarising},
\begin{equation}
\begin{split}
&2\sqrt{2} - S_{n,\mathrm{dep}}^\star(p) = \Theta(p^{\alpha_n}), \\
&\alpha_n = 1+r_{\max}(n) = 1 + \left\lfloor \frac{d_{\max}(n)-1}{2} \right\rfloor.
\end{split}
\label{eq:exponent}
\end{equation}
In particular, achieving a deficit $O(p^{r+1})$ requires $d_{\max}(n) \ge 2r+1$, and hence $n \ge 4r+1$ by the quantum Singleton bound (Appendix~B).

\textit{Phase-flip noise and encoding rigidity.---} When noise is biased to a single axis—independent phase flips ($Z$ errors) with probability $p$—the physical-qubit requirements drop sharply. One logical qubit can then be protected using the $n$-qubit phase-flip repetition encoding,\begin{equation}|0_L\rangle = |+\rangle^{\otimes n},\qquad|1_L\rangle = |-\rangle^{\otimes n},\qquad|\pm\rangle = \frac{|0\rangle \pm |1\rangle}{\sqrt{2}}.\label{eq:repetition}\end{equation}Correcting any single phase flip requires $n=3$ physical qubits per laboratory for a single logical qubit (CHSH), and $n=5$ physical qubits for the two logical qubits self-tested by the Magic Square game; Table~\ref{tab:minima} of Appendix~B summarises these minima alongside the five-qubit depolarising threshold of Theorem~\ref{thm:five}. At the minimum storage size, protection also uniquely fixes the encoding. For independent phase flips on both sides with $n=2r+1$ qubits per laboratory, every state $\rho$ (and every limit point of a $p$-dependent family $\rho(p)$ as $p \to 0$) achieving a CHSH deficit $o(p^r)$ must be a repetition encoding~\eqref{eq:repetition} of a maximally entangled logical pair, up to logical basis changes and local physical unitaries diagonal in the computational basis, with no nontrivial auxiliary subsystem remaining. Appendix~B proves this rigidity and gives the exact leading deficit coefficient.

\section{At finite noise, optimal Bell tests strictly outperform logical recovery}

In the previous section, we have seen that eliminating the leading-order loss in a self-testing Bell experiment forces a quantum error-correcting code, imposing lower bounds on the number of physical qubits. In this section, we investigate the complementary question: when few physical qubits are available to correct the errors, so that loss at leading order is unavoidable, how should those qubits be used at finite noise? A natural benchmark is a protocol of local recovery followed by a fixed measurement, in which each laboratory first maps its noisy physical qubits back to a single logical qubit and then performs a fixed Bell measurement on the recovered state. We show that an optimal Bell test can strictly outperform any such protocol. In particular, because a collective measurement need not discard error-detection (syndrome) information before measuring, it can learn how reliable the corrupted state is and adapt the measurement settings accordingly, strictly reducing the Bell deficit even when no recovery map can improve the logical state itself.

To illustrate this distinction and prove an exact analytical separation showing how optimal Bell tests outperform pure logical qubit recovery strategies, we specialise to the CHSH Bell test with independent phase flips acting on Alice's laboratory alone. Consider the scenario where Alice holds $n$ physical qubits, each independently undergoing the channel $\mathcal{Z}_p(\tau) = (1-p)\tau + p Z\tau Z$, while Bob holds a noiseless system $\mathcal{H}_B$ of arbitrary finite dimension. The laboratories neither communicate nor discard trials. 

The optimal CHSH value in this scenario is given as
\begin{equation}
S_n^\star(p) = \max_{\mathcal{H}_B, \rho, A_x, B_y} \operatorname{Tr}\left[\left((\mathcal{Z}_p^{\otimes n} \otimes \mathcal{I}_B)(\rho) \right) B_{\mathrm{CHSH}}\right],\label{eq:Snphase}
\end{equation}
where $B_{\mathrm{CHSH}}$ is the CHSH operator as in Eq.~\eqref{eq:Sndep}, and the maximum is taken over all Hilbert spaces $\mathcal{H}_B$ of finite dimension, all states $\rho$ on $(\mathbb{C}^2)^{\otimes n} \otimes \mathcal{H}_B$, and all Hermitian operators $-I \preceq A_x \preceq I$ on $(\mathbb{C}^2)^{\otimes n}$ and $-I \preceq B_y \preceq I$ on $\mathcal{H}_B$ ($x,y \in \{0,1\}$). We reserve $S_{n,\mathrm{dep}}^\star(p)$ for the depolarising optimum on both sides in Theorem~\ref{thm:five}. For each phase error pattern $s \in \{0,1\}^n$ of Hamming weight $\vert{}s\vert{}$, write
\begin{equation}
P_s = p^{|s|}(1-p)^{n-|s|}\label{eq:Ps}
\end{equation}
for its probability, and let $\bar{s}$ denote its bitwise complement. We first determine the exact optimum $S_n^\star(p)$ when Alice performs general collective measurements, allowing her to use syndrome information to guide her measurement instead of tracing out the syndrome in a recovery step.

\begin{theorem}[Exact CHSH optimum under phase flips on one side]
\label{thm:exact}
For $0 \le p \le \tfrac{1}{2}$, the maximal CHSH value in this setting is given as
\begin{equation}
S_n^\star(p) = 2\sqrt{2} \sum_{\{s,\bar{s}\}} \sqrt{P_s^2 + P_{\bar{s}}^2},
\label{eq:exact}
\end{equation}
where the sum runs over all $2^{n-1}$ unordered complementary pairs $\{s,\bar{s}\} \subset \{0,1\}^n$.
\end{theorem}
The same formula holds for independent non-identical phase-flip probabilities $p_i \in [0,1/2]$ with $P_s = \prod_{i=1}^n p_i^{s_i}(1-p_i)^{1-s_i}$; we prove this extension in Appendix~C.

The repetition encoding~\eqref{eq:repetition} of the maximally entangled logical state $|\Phi_L^+\rangle = (|0_L\rangle|0\rangle + |1_L\rangle|1\rangle)/\sqrt{2}$ attains the optimum~\eqref{eq:exact}. By measuring the Pauli products $X_1 X_j$ ($j = 2, \dots, n$), Alice learns which qubits experienced the same phase flip as the first qubit without disturbing the logical state. Because an error pattern $s$ and its bitwise complement $\bar{s}$ yield identical outcomes, this measurement identifies the unordered pair $\{s,\bar{s}\}$ as her error syndrome. Since $Z^{\otimes n}$ exchanges $|0_L\rangle$ and $|1_L\rangle$, the two patterns $s$ and $\bar{s}$ consistent with a given syndrome differ by a logical flip. Each syndrome $\{s,\bar{s}\}$ occurs with total probability $w_s$ and leaves a conditional logical bias $m_s$, given by
\begin{equation}
w_s = P_s + P_{\bar{s}},
\qquad
m_s = \frac{|P_s - P_{\bar{s}}|}{P_s + P_{\bar{s}}}.
\label{eq:syndromebias}
\end{equation}
Here $m_s$ is the difference between the conditional probabilities $P_s/w_s$ and $P_{\bar{s}}/w_s$ of the two consistent patterns: $m_s = 1$ means the syndrome identifies the error with certainty, whereas $m_s = 0$ means a uniform mixture of no flip and a logical flip. Conditional quantities such as $m_s$ are defined only for syndromes of positive probability.

To attain the conditional CHSH optimum $2\sqrt{1+m_s^2}$ simultaneously across all syndromes, Alice first applies the phase flips corresponding to the more probable pattern in $\{s,\bar{s}\}$, returning the state to the code space. This correction cancels the more probable error while turning the complementary error into a residual logical flip $X_L = Z^{\otimes n}$. The resulting mixture of no error and a logical $X_L$ flip leaves $\langle X_L \otimes X \rangle = 1$ unchanged while reducing $\langle Z_L \otimes Z \rangle$ to $m_s$. Bob fixes his observables to $B_0 = X$ and $B_1 = Z$, independent of $p$, while Alice measures
\begin{equation}
A_0^{(s)} = \frac{X_L + m_s Z_L}{\sqrt{1+m_s^2}},
\qquad
A_1^{(s)} = \frac{X_L - m_s Z_L}{\sqrt{1+m_s^2}},
\label{eq:explicitmeas}
\end{equation}
depending solely on her local syndrome record. Each syndrome yields the conditional CHSH value $2\sqrt{1+m_s^2}$, and averaging over all syndromes with their probabilities $w_s$ gives $2\sum_{\{s,\bar{s}\}} w_s\sqrt{1+m_s^2}$, directly reproducing Eq.~\eqref{eq:exact} with no communication or postselection (Appendix~C). For the converse, the matching upper bound is maximised by pairing large error probabilities with small ones, and complementary patterns $\{s,\bar{s}\}$ realise precisely that reverse ordering (Appendix~C).

The case of two physical qubits illustrates the mechanism directly. Alice measures $X_1 X_2$: an even outcome ($+1$) indicates either no phase flip or flips on both qubits, whereas an odd outcome ($-1$) occurs with probability $2p(1-p)$ and indicates a single flip with no information about which qubit was affected. On the odd branch, the conditional bias vanishes ($m_s = 0$), so the state retains the perfect correlation $\langle X_L \otimes X \rangle = 1$ while losing $\langle Z_L \otimes Z \rangle$ completely. Retaining the syndrome allows Alice to adapt to this loss of reliability by setting $A_0^{(s)} = A_1^{(s)} = X_L$ in Eq.~\eqref{eq:explicitmeas}, securing a conditional CHSH value of $2$ with Bob's measurements held fixed and every trial included. By Eq.~\eqref{eq:exact}, this yields
\begin{equation}
\begin{aligned}
S_2^\star(p) &= 2\sqrt{2}\sqrt{(1-p)^4 + p^4} + 4p(1-p) \\
&= 2\sqrt{2} - 4(\sqrt{2}-1)p + O(p^2).
\end{aligned}
\label{eq:S2phase}
\end{equation}
If Alice instead recovers to a single logical qubit before measuring, discarding the syndrome removes the ability to adapt on the ambiguous branch, and the CHSH value falls to the single qubit optimum $S_1^\star(p) = 2\sqrt{1+(1-2p)^2} = 2\sqrt{2} - 2\sqrt{2}\,p + O(p^2)$. Keeping the reliability record therefore reduces the leading CHSH deficit from $2\sqrt{2}\,p$ to $4(\sqrt{2}-1)p$, a relative reduction of $\sqrt{2}-1 \simeq 41.4\%$. Thus two physical qubits strictly reduce the linear loss, whereas three are needed to eliminate it.

This behaviour extends to every code length: for $0 < p < 1/2$, the exact optimum is strictly increasing in $n$, satisfying $S_{n+1}^\star(p) > S_n^\star(p)$. Every additional physical qubit improves the Bell score, including the step from an odd code length to an even one. More precisely, the small $p$ deficit $2\sqrt{2} - S_n^\star(p)$ scales as $p^{\lceil n/2 \rceil}$: every step from an odd code length to the next even length multiplies the leading coefficient by $2-\sqrt{2}$, a relative reduction of $\sqrt{2}-1\simeq 41.4\%$, without changing the power of $p$, whereas reaching the next odd length allows one additional phase flip to be corrected and raises the leading power of $p$ by one (Appendix~C). Written in terms of $\eta = 1 - 2p$, the optima for $n = 1$ and $n = 2$ take the compact form
\begin{equation}
\begin{aligned}
S_1^\star(p) &= 2\sqrt{1+\eta^2}, \\
S_2^\star(p) &= \sqrt{1+6\eta^2+\eta^4} + 1 - \eta^2,
\end{aligned}
\label{eq:S1S2eta}
\end{equation}
with $S_2^\star(p) > S_1^\star(p)$ for all $0 < \eta < 1$; Figure~\ref{fig:overview}(c) plots both.

\textit{CHSH value with logical qubit recovery alone.---} Suppose that in contrast to the above analysis, Alice first recovers a single logical qubit independently of her input and retains no syndrome record. As shown in Appendix~D, majority recovery attains the optimal entanglement fidelity $F_n^\star(p)$~\cite{Schumacher1996}. The optimal worst-case memory error $Q_n^\star(p)$, measured by half the diamond-norm distance from the identity channel, satisfies $Q_n^\star(p) = 1 - F_n^\star(p)$. Using the two-qubit CHSH criterion~\cite{Horodecki1995}, we further prove in Appendix~D that the largest CHSH value attainable after recovery to a single qubit is
\begin{equation}
S_{\mathrm{mem}}^\star(n,p) = 2\sqrt{1 + \bigl(2F_n^\star(p) - 1\bigr)^2}.
\label{eq:memoryCHSH}
\end{equation}
In fact, for every odd blocklength $n$, $F_{n+1}^\star(p) = F_n^\star(p)$ and $Q_{n+1}^\star(p) = Q_n^\star(p)$ (in particular, $F_2^\star(p) = F_1^\star(p) = 1 - p$ and $Q_2^\star(p) = Q_1^\star(p) = p$), so no odd-to-even increase improves either memory measure or $S_{\mathrm{mem}}^\star(n,p)$. Let $m$ denote the random variable taking value $m_s$ with probability $w_s$ from Eq.~\eqref{eq:syndromebias}. Because discarding the syndrome averages the conditional biases into a single effective bias $\mathbb{E}m = 2F_n^\star(p) - 1$, the two optima compare directly as
\begin{equation}
\begin{aligned}
S_n^\star(p) &= 2\mathbb{E}\sqrt{1+m^2}, \\
S_{\mathrm{mem}}^\star(n,p) &= 2\sqrt{1 + (\mathbb{E}m)^2}.
\end{aligned}
\label{eq:directmemory}
\end{equation}
Since $m \mapsto \sqrt{1+m^2}$ is strictly convex, Jensen's inequality yields $S_n^\star(p) > S_{\mathrm{mem}}^\star(n,p)$ whenever the conditional biases $m_s$ differ across syndromes of positive probability. This strict separation holds for every $n \ge 2$ and $0 < p < 1/2$ (Appendix~D).

\textit{How much syndrome information is needed.---} For identical phase flips, the conditional bias $m_s$ depends on the syndrome $\{s,\bar{s}\}$ only through the reliability level $k(s) = \min\{|s|, n-|s|\}$ (where $|s|$ is the Hamming weight of $s$), which takes $\lfloor n/2 \rfloor + 1$ distinct values. Suppose instead that, before receiving her Bell input, Alice recovers a single qubit together with a classical flag taking at most $L$ values and later measures that qubit conditioned on the flag. Varying $L$ from $1$ to $\lfloor n/2 \rfloor + 1$ interpolates between pure qubit recovery and the full reliability record. The largest CHSH value attainable is then
\begin{equation}
S_{n,L}^\star(p) = 2 \max_{\mathcal{P}} \sum_{C \in \mathcal{P}} \sqrt{W_C^2 + M_C^2},
\label{eq:flagCHSH}
\end{equation}
where the maximum runs over partitions $\mathcal{P}$ of $\{0, 1, \dots, \lfloor n/2 \rfloor\}$ into at most $L$ groups $C$, and
\begin{equation}
\begin{aligned}
W_C &= \sum_{\{s,\bar{s}\}:\,k(s) \in C} w_s, \\
M_C &= \sum_{\{s,\bar{s}\}:\,k(s) \in C} w_s m_s,
\end{aligned}
\label{eq:flagweights}
\end{equation}
with $k(s) = \min\{|s|, n - |s|\}$ and $w_s = P_s + P_{\bar{s}}$, $w_s m_s = |P_s - P_{\bar{s}}|$ from Eq.~\eqref{eq:syndromebias}; thus $W_C$ is the total probability of group $C$ and $M_C$ is its probability-weighted bias (Appendix~D, Theorem~\ref{thm:register-supp}). The repetition encoding attains Eq.~\eqref{eq:flagCHSH}: Alice applies the phase-flip correction for the more probable pattern in each complementary pair, retains only the label of the group $C$ containing $k(s)$, and later measures Eq.~\eqref{eq:explicitmeas} with $m_s$ replaced by the group's average bias $M_C/W_C$, while Bob keeps $B_0 = X$ and $B_1 = Z$ fixed. Each group $C$ then contributes $2W_C\sqrt{1+(M_C/W_C)^2} = 2\sqrt{W_C^2+M_C^2}$. Because the conditional bias is monotone in $k(s)$, an optimal partition can always be chosen with consecutive reliability levels in each group. For $0 < p < 1/2$, every additional flag value strictly increases $S_{n,L}^\star(p)$ up to $L = \lfloor n/2 \rfloor + 1$, the smallest flag size attaining $S_n^\star(p)$. A short flag is nevertheless nearly optimal: $0 \le S_n^\star(p) - S_{n,L}^\star(p) \le 1/(4L^2)$, independently of $n$ and $p$.

Finally, the separation between $S_n^\star(p)$ and $S_{\mathrm{mem}}^\star(n,p)$ is neither a finite-$n$ effect nor specific to independent noise. In the large-blocklength scaling $\eta = 1 - 2p = a/\sqrt{n}$ with fixed $a > 0$, $S_n^\star(p)$ converges to a strictly larger limit than $S_{\mathrm{mem}}^\star(n,p)$ as $n \to \infty$ (Appendix~D). Likewise, for correlated two-qubit dephasing, both optima admit exact closed forms and separate strictly whenever pairing the largest error probability with the smallest and the two intermediate probabilities with each other yields distinct conditional biases (Appendix~C).

\section{Conclusions}

In this paper, we have shown two interesting results on when protecting Bell nonlocality requires quantum error correction. First, in the weak-noise regime, protecting a self-testing Bell maximum against weak local noise forces quantum error correction, even though the experiment returns only classical outcomes and no logical encoding is specified in advance. For independent stochastic errors, this connection holds order by order, translating quantum coding bounds into fundamental limits on protecting Bell nonlocality.

On the other hand, we have also seen that recovery to a single logical qubit alone need not preserve all information useful to a Bell experiment. Under independent one-sided phase flips, every odd-to-even increase in blocklength multiplies the leading CHSH deficit by $2-\sqrt{2}$, a relative reduction of $\sqrt{2}-1\simeq 41.4\%$, without improving either the optimal entanglement fidelity or the worst-case memory error. More generally, for $n$ identical independent phase flips with $0<p<1/2$, the largest CHSH value attainable with one recovered qubit and a classical flag of at most $L$ values is fixed by the optimal grouping of the reliability levels: each additional flag value strictly increases the optimum up to $L = \lfloor n/2 \rfloor + 1$, although a short flag already approaches the unrestricted optimum within $1/(4L^2)$.


Protecting Bell nonlocality against noise thus relies on two distinct ingredients: quantum error correction to safeguard the logical state, and syndrome records to guide measurement adaptation when residual errors remain. Treating error information as an operational resource (rather than overhead erased during decoding) points to a broader design principle for future investigations in noisy self-testing and device-independent protocols.

\paragraph{Use of AI tools.}
The authors' initial intuition was that protecting a self-testing Bell optimum would amount to quantum error correction. The advantage at finite noise, obtained by retaining classical information about the errors, was the surprising result that required development. The authors developed the proofs using ChatGPT 6.3 Astra and Grok 4 by xAI, through iterative discussions and feedback from the authors. The authors verified all steps and take full responsibility for the correctness of the results.

\textit{Acknowledgments.---} We acknowledge support from the General Research Fund (GRF) Grant No.\ 17307925, and the Research Impact Fund (RIF) Grant No.\ R7035-21.

\bibliography{protection_letter_2026-12-26_fifth}


\twocolumngrid

\appendix*
\setcounter{equation}{0}%
\makeatletter\def\theequation@prefix{A}\makeatother%
\makeatletter
\renewcommand{\theHequation}{A.\arabic{equation}}%
\makeatother

\section{Appendix A: Why protecting a Bell maximum forces quantum error correction}
\label{app:mechanism}

This appendix proves Theorem~\ref{thm:protection}. The proof rests on two observations. First, since no strategy can exceed the quantum maximum, a loss on one error branch cannot be compensated by a gain on another. Eliminating the linear loss therefore requires a single strategy to attain the maximum on the source and on every leading one-sided error state. Second, self-testing then extracts the same pure entangled state from all these states. Since each error acts in only one laboratory, the full local rank of the target forces the extracted error to act trivially on the logical subsystem. This is precisely the structure required for quantum error correction. The structural part of the argument does not depend on the noise model, so we prove it first, as a lemma, and then show that first-order protection is exactly the hypothesis of that lemma.

We first restate the theorem in full, so that the appendix can be read on its own.

\begin{theoremstar}[First-order protection and subsystem correction]
Consider a Bell functional with quantum maximum $\beta_Q$ satisfying the following assumptions.

\medskip
\noindent\textbf{A1. Self-testing of a pure target.} The maximum $\beta_Q$ is attained by a pure target entangled state $|\phi\rangle$ and local measurements. Every strategy attaining $\beta_Q$ admits local isometries extracting $|\phi\rangle$ tensored with an auxiliary state, and the reduced state of $|\phi\rangle$ in each laboratory $X$ has full rank on its logical space $\mathbb{C}^{K_X}$.

\medskip
\noindent\textbf{A2. Fixed finite-dimensional source.} The laboratories initially share an arbitrary state $\rho$ on $\bigotimes_X\mathcal{H}_X$, where the physical spaces are finite-dimensional. The state may be mixed and may contain entanglement beyond the target. Neither $\rho$ nor the physical dimensions depend on the noise strength $t$, and no encoding is assumed.

\medskip
\noindent\textbf{A3. Weak local noise.} The noisy state admits the expansion
\begin{equation}
\label{eq:SdriftSupp}
\begin{aligned}
 \rho_t&=\rho+t\mathcal{L}(\rho)+R_t,\\
 \mathcal{L}(\rho)&=A\rho+\rho A^\dagger+\sum_{X,a}L_{X,a}\rho L_{X,a}^\dagger,
\end{aligned}
\end{equation}
where each leading irreversible local error $L_{X,a}$ acts only in laboratory $X$, the collection of errors is finite, $A$ collects the remaining first-order evolution, and $\|R_t\|_1=o(t)$. After the noise acts, each laboratory may apply any local recovery and Bell measurement, using fresh local ancillas, and the strategy may depend on $t$. The laboratories cannot communicate, receive no external record of which errors occurred, and cannot postselect.

Let $\Delta_{\mathrm{opt}}(t)$ denote the difference between $\beta_Q$ and the largest Bell score obtainable from $\rho_t$ by these local recoveries and measurements. The source is protected to first order if $\Delta_{\mathrm{opt}}(t)=o(t)$.

Then $\Delta_{\mathrm{opt}}(t)=o(t)$ if and only if there exist finite-dimensional auxiliary spaces $G_X$, a state $\sigma$ on $\bigotimes_X G_X$ whose marginals $\sigma_X$ have full rank on $G_X$, and local isometries $V_X:\mathbb{C}^{K_X}\otimes G_X\to\mathcal{H}_X$ such that
\begin{equation*}
 \rho=\Bigl(\bigotimes_X V_X\Bigr)\bigl(|\phi\rangle\langle\phi|\otimes\sigma\bigr)\Bigl(\bigotimes_X V_X\Bigr)^\dagger,
\end{equation*}
which is Eq.~\eqref{eq:targetsubsystem}, and, for every laboratory $X$,
\begin{equation*}
 V_X^\dagger E^\dagger F V_X=I_{K_X}\otimes g^X_{EF}
\end{equation*}
for all $E,F\in\{I\}\cup\{L_{X,a}\}_a$, where $g^X_{EF}$ acts on $G_X$. This is Eq.~\eqref{eq:propsubKL}. Whenever these conditions hold, fixed local recoveries and measurements, independent of $t$, achieve a deficit $O(\|R_t\|_1)$.
\end{theoremstar}

The first displayed condition says that the source already contains the target $|\phi\rangle$ in a logical subsystem, tensored with an auxiliary state $\sigma$ that may be mixed and entangled across laboratories. The second is the subsystem correction condition: the overlap of the images of two errors depends on the logical inputs only through their inner product, the remaining factor acting only on the auxiliary space. A single local recovery can therefore reverse the leading errors on the logical subsystem without restoring $\sigma$.

We write $E^{(X)}$ for the operator that acts as $E$ in laboratory $X$ and as the identity in every other laboratory. A local strategy is a choice of local measurements in every laboratory, after any local recovery and the introduction of any fresh local ancillas.

\begin{lemma}[Common optimality and subsystem correction]
\label{thm:commonopt}
Assume A1 and A2, and let $\mathsf{E}_X$ be any finite family of local operators in laboratory $X$ containing the identity. The following are equivalent.
\begin{enumerate}
\item[(a)] A single local strategy attains $\beta_Q$ on $\rho$ and on every nonzero normalised one-sided error state proportional to $E^{(X)}\rho E^{(X)\dagger}$, with $E\in\mathsf{E}_X$.
\item[(b)] The source admits the decomposition~\eqref{eq:targetsubsystem} and satisfies the subsystem correction conditions~\eqref{eq:propsubKL} for all $E,F\in\mathsf{E}_X$ in every laboratory.
\end{enumerate}
Under these conditions, fixed local recoveries followed by the ideal Bell measurements attain $\beta_Q$ after every nonzero product of the designated local errors, including products of errors acting in several laboratories.
\end{lemma}

\begin{proof}
We first prove (a)$\Rightarrow$(b). The essential point is that all the error states admit a common extraction of the self-tested target.

Let $\{\rho_s\}_s$ consist of $\rho$ and all the nonzero normalised one-sided error states in (a). There are finitely many of them. Since the same strategy is optimal on every $\rho_s$, it is also optimal on any strictly positive mixture $\bar\rho=\sum_s q_s\rho_s$, with $q_s>0$ and $\sum_s q_s=1$, because the Bell score is linear in the state. By self-testing, the common strategy determines local extraction maps, independent of the label $s$. Their Stinespring dilations are local isometries $T_X:\mathcal{H}_X\to\mathbb{C}^{K_X}\otimes J_X$, where $J_X$ is the auxiliary output of laboratory $X$. Writing $T=\bigotimes_X T_X$,
\[
 T\bar\rho T^\dagger=|\phi\rangle\langle\phi|\otimes\bar\sigma .
\]
The reduced logical state is pure. Since it is a strictly positive mixture of the reduced logical states of the $\rho_s$, each of which is a state, and a pure state is an extreme point of the set of states, each of these reduced logical states equals $|\phi\rangle\langle\phi|$. A state whose reduction is pure is the product of that pure state with the state of the remaining systems, so
\begin{equation}
 T\rho_s T^\dagger=|\phi\rangle\langle\phi|\otimes\sigma_s
 \label{eq:Sextract}
\end{equation}
for every $s$, with the same isometries $T_X$. The same identity holds for an unnormalised operator $E^{(X)}\rho E^{(X)\dagger}$, because normalisation multiplies both sides by the same positive number.

In particular, write $T\rho T^\dagger=|\phi\rangle\langle\phi|\otimes\sigma$, and set $G_X=\operatorname{supp}\sigma_X$. Since the target has full local rank, the support of the extracted marginal in laboratory $X$ is $\mathbb{C}^{K_X}\otimes G_X$. This space is contained in the range of $T_X$, so
\[
 V_X=T_X^\dagger\big|_{\mathbb{C}^{K_X}\otimes G_X}:\mathbb{C}^{K_X}\otimes G_X\to\mathcal{H}_X
\]
is an isometry. Every vector in the support of $T\rho T^\dagger$ lies in $\bigotimes_X(\mathbb{C}^{K_X}\otimes G_X)$, so the support of $\rho$ lies in the range of $\bigotimes_X V_X$, and
\[
 \rho=\Bigl(\bigotimes_X V_X\Bigr)\bigl(|\phi\rangle\langle\phi|\otimes\sigma\bigr)\Bigl(\bigotimes_X V_X\Bigr)^\dagger ,
\]
which is~\eqref{eq:targetsubsystem}. We identify $G_X$ with its inclusion in $J_X$, so that $T_XV_X$ acts as the identity on $\mathbb{C}^{K_X}\otimes G_X$.

We now show that each extracted error acts trivially on the entire logical subsystem. Purify $\sigma$ to a pure state $|s\rangle$ on $\bigl(\bigotimes_X G_X\bigr)R$, where $R$ is a purifying reference. The reduced state of $|s\rangle$ on $G_X$ is faithful, because $G_X=\operatorname{supp}\sigma_X$. Fix a laboratory $X$ and an error $E\in\mathsf{E}_X$ for which $E^{(X)}\rho E^{(X)\dagger}\neq0$. Applying the extraction identity to the purified source, and using that the extraction in every laboratory $Y\neq X$ acts as the identity on the logical system of $Y$ and on $G_Y$, because the error acts only in $X$, gives
\begin{equation}
 \bigl(T_XEV_X\otimes I\bigr)\bigl(|\phi\rangle\otimes|s\rangle\bigr)=|\phi\rangle\otimes|s_E\rangle
 \label{eq:Sjumpstate}
\end{equation}
for some possibly unnormalised auxiliary vector $|s_E\rangle$, including the purifying reference $R$. Indeed, the purified error branch is a vector whose reduced logical state is proportional to $|\phi\rangle\langle\phi|$ by~\eqref{eq:Sextract}, and a vector whose reduced logical state is proportional to a pure state factorises across the logical and auxiliary systems.

To see the consequence of~\eqref{eq:Sjumpstate}, write the Schmidt decomposition of the target across $X$ and the remaining laboratories as
\[
 |\phi\rangle=\sum_j\sqrt{\lambda_j^{(X)}}\,|j\rangle_X|\chi_j\rangle_{\overline X},
 \qquad \lambda_j^{(X)}>0,
\]
and expand $T_XEV_X=\sum_{i,j}|i\rangle\langle j|\otimes E_{ij}$, with operators $E_{ij}$ from $G_X$ to the extra output of $T_X$. The coefficients $\lambda_j^{(X)}$ are positive because the reduced state of $|\phi\rangle$ in laboratory $X$ has full rank. Comparing coefficients of the orthonormal vectors $|i\rangle_X|\chi_j\rangle_{\overline X}$ in~\eqref{eq:Sjumpstate} gives
\[
 \sqrt{\lambda_j^{(X)}}\,(E_{ij}\otimes I)|s\rangle=\delta_{ij}\sqrt{\lambda_i^{(X)}}\,|s_E\rangle .
\]
The map $C\mapsto(C\otimes I)|s\rangle$ is injective on operators from $G_X$, because $\|(C\otimes I)|s\rangle\|^2=\operatorname{Tr}(C^\dagger C\,\sigma_X)$ and $\sigma_X$ is faithful on $G_X$. Consequently all off-diagonal blocks $E_{ij}$ vanish and all diagonal blocks coincide, so
\begin{equation}
 T_XEV_X=I_{K_X}\otimes A_{X,E}
 \label{eq:Sinclusion}
\end{equation}
for some operator $A_{X,E}:G_X\to J_X$. Although optimality was required only for the particular entangled state $|\phi\rangle$, the extracted error thus acts trivially on every logical state. The same conclusion holds for the identity, with $A_{X,I}$ the inclusion of $G_X$.

One case remains: an error $E\in\mathsf{E}_X$ for which $E^{(X)}\rho E^{(X)\dagger}=0$. The corresponding state is omitted from the family on which the common strategy is maximal, so the extraction does not constrain $E$ directly. The reduced state $\rho_X$ of $\rho$ in laboratory $X$ is $V_X(\Lambda_X\otimes\sigma_X)V_X^\dagger$, where $\Lambda_X$ is the reduced state of $|\phi\rangle$, and $\Lambda_X\otimes\sigma_X$ is faithful on $\mathbb{C}^{K_X}\otimes G_X$. Thus $\rho_X$ is faithful on the range of $V_X$. Taking the partial trace over the other laboratories, $E^{(X)}\rho E^{(X)\dagger}=0$ implies $E\rho_XE^\dagger=0$, so $EV_X=0$ and $T_XEV_X=0$. The factorisation~\eqref{eq:Sinclusion} therefore holds with $A_{X,E}=0$.

Since $T_X^\dagger T_X=I$, comparing any two errors $E,F\in\mathsf{E}_X$ gives
\begin{align*}
 V_X^\dagger E^\dagger F V_X
 &=(T_XEV_X)^\dagger(T_XFV_X)\\
 &=I_{K_X}\otimes A_{X,E}^\dagger A_{X,F},
\end{align*}
which is~\eqref{eq:propsubKL} with $g^X_{EF}=A_{X,E}^\dagger A_{X,F}$.

Conversely, suppose (b) holds. We construct a local recovery directly from the correction conditions. Fix a laboratory and suppress the index $X$. Choose a unit logical vector $|0\rangle$ and define
\[
 A_E|g\rangle:=EV\bigl(|0\rangle\otimes|g\rangle\bigr),
\]
where $V$ denotes $V_X$. Equation~\eqref{eq:propsubKL} implies $A_E^\dagger A_F=g_{EF}$. In particular,
\[
 \bigl\langle EV(\psi\otimes g)\big|FV(\psi'\otimes g')\bigr\rangle
 =\langle\psi|\psi'\rangle\,\langle A_Eg|A_Fg'\rangle .
\]
Therefore the assignment
\begin{equation}
 EV\bigl(|\psi\rangle\otimes|g\rangle\bigr)
 \longmapsto
 |\psi\rangle\otimes A_E|g\rangle
 \label{eq:Sdecode}
\end{equation}
preserves all pairwise inner products. It is well defined even when the vectors $EV(|\psi\rangle\otimes|g\rangle)$ are linearly dependent: if a linear combination of such vectors vanishes, the corresponding combination of the assigned vectors has the same squared norm, because all pairwise inner products agree, and therefore also vanishes. The assignment thus defines an isometry on the span of the error images, and extends to an isometry $W$ on the full physical space, enlarging the auxiliary output if necessary. By construction,
\[
 WEV=I_K\otimes A_E
 \qquad(E\in\mathsf{E}).
\]

Applying this construction in every laboratory and discarding the auxiliary outputs gives local recovery channels $\mathcal{R}_X(\tau)=\operatorname{Tr}_{J'_X}(W_X\tau W_X^\dagger)$, independent of any noise parameter. The auxiliary state $\sigma$ may be mixed and correlated across laboratories. For a product error $E=\bigotimes_X E_X$, write $A_E=\bigotimes_X A_{X,E_X}$, and write $W=\bigotimes_X W_X$ and $V=\bigotimes_X V_X$. The factorisation $W_X E_X V_X=I_{K_X}\otimes A_{X,E_X}$ in each laboratory gives $WEV=I_{\mathrm{log}}\otimes A_E$. Since $\rho=V\bigl(|\phi\rangle\langle\phi|\otimes\sigma\bigr)V^\dagger$,
\[
 WEV\bigl(|\phi\rangle\langle\phi|\otimes\sigma\bigr)V^\dagger E^\dagger W^\dagger
 =|\phi\rangle\langle\phi|\otimes A_E\sigma A_E^\dagger.
\]
Discarding the auxiliary outputs therefore gives
\[
 \Bigl(\bigotimes_X\mathcal{R}_X\Bigr)(E\rho E^\dagger)
 =\operatorname{Tr}(A_E\sigma A_E^\dagger)\,|\phi\rangle\langle\phi|.
\]
Every nonzero normalised branch therefore recovers the same logical target, including branches with errors in several laboratories. The ideal Bell measurements attain $\beta_Q$ on $|\phi\rangle$, so they attain $\beta_Q$ on every nonzero recovered branch. Absorbing the recoveries into the measurements gives one local strategy that is maximal on the source and on every nonzero normalised one-sided error state, and also after every nonzero product of the designated local errors. This proves (a) and the final assertion.
\end{proof}

Without a small noise parameter, the same mechanism shows that a fixed strategy maximal on the source and after every unknown one-sided local error forces the same correctable logical subsystem. The one-sided restriction is essential: $Z_A\otimes Z_B$ leaves $|\Phi^+\rangle$ unchanged, so a fixed CHSH strategy can stay maximal, yet an unencoded qubit does not correct the local phase flip $Z$.

We now show that first-order protection is equivalent to the common optimality condition of Lemma~\ref{thm:commonopt}.

\begin{proof}[Proof of Theorem~\ref{thm:protection}]
For a local measurement strategy $\mathsf{M}$, let $B_{\mathsf{M}}$ denote its Bell operator and define the deficit operator $D_{\mathsf{M}}=\beta_Q I-B_{\mathsf{M}}$. No quantum strategy scores above $\beta_Q$, so $D_{\mathsf{M}}\succeq0$ for every local strategy. Local recoveries and fresh ancillas can be absorbed into the measurements. The resulting strategy space $\mathfrak{M}$ is compact, since the physical spaces are finite-dimensional.

If the source $\rho$ cannot attain $\beta_Q$, its optimal score is strictly smaller than $\beta_Q$. The optimal score depends continuously on the state, and $\rho_t\to\rho$ in trace norm, so $\Delta_{\mathrm{opt}}(t)$ tends to the positive deficit of $\rho$ and first-order protection fails. Otherwise, let $\mathfrak{M}_0(\rho)=\{\mathsf{M}\in\mathfrak{M}:\operatorname{Tr}(D_{\mathsf{M}}\rho)=0\}$ be the nonempty compact set of optimal noiseless strategies.

Define $f(\mathsf{M})=\operatorname{Tr}(D_{\mathsf{M}}\rho)$ and $g(\mathsf{M})=\operatorname{Tr}\bigl(D_{\mathsf{M}}\mathcal{L}(\rho)\bigr)$. Both functions are continuous and $f\ge0$. The deficit operators are bounded, $C_\beta:=\max_{\mathsf{M}\in\mathfrak{M}}\|D_{\mathsf{M}}\|_\infty<\infty$, so Eq.~\eqref{eq:SdriftSupp} gives
\begin{equation}
 \operatorname{Tr}(D_{\mathsf{M}}\rho_t)=f(\mathsf{M})+t\,g(\mathsf{M})+o(t),
 \label{eq:Sunif}
\end{equation}
uniformly in $\mathsf{M}$, since $|\operatorname{Tr}(D_{\mathsf{M}}R_t)|\le C_\beta\|R_t\|_1$ and $\|R_t\|_1=o(t)$.

It follows that
\begin{equation}
 \Delta_{\mathrm{opt}}(t)=t\min_{\mathsf{M}\in\mathfrak{M}_0(\rho)}g(\mathsf{M})+o(t).
 \label{eq:kappaexpSupp}
\end{equation}
Indeed, a minimiser $\mathsf{M}_*$ of $g$ on $\mathfrak{M}_0(\rho)$ is used at every $t$ to give the upper bound $\Delta_{\mathrm{opt}}(t)\le\operatorname{Tr}(D_{\mathsf{M}_*}\rho_t)=t\,g(\mathsf{M}_*)+o(t)$, so $\Delta_{\mathrm{opt}}(t)=O(t)$. Conversely, any optimal noisy strategy $\mathsf{M}_t$ satisfies $f(\mathsf{M}_t)\le\Delta_{\mathrm{opt}}(t)+t\,|g(\mathsf{M}_t)|+o(t)=O(t)$ by~\eqref{eq:Sunif} and the upper bound, since $g$ is bounded. Thus $f(\mathsf{M}_t)\to0$, and every accumulation point of $\mathsf{M}_t$ belongs to $\mathfrak{M}_0(\rho)$. Since $f\ge0$,
\[
 \frac{\Delta_{\mathrm{opt}}(t)}{t}\ge g(\mathsf{M}_t)-\frac{C_\beta\|R_t\|_1}{t}.
\]
Choose $t_n\downarrow0$ so that $\Delta_{\mathrm{opt}}(t_n)/t_n$ tends to $\liminf_{t\downarrow0}\Delta_{\mathrm{opt}}(t)/t$, and pass to a convergent subsequence. Compactness and continuity then yield
\[
 \liminf_{t\downarrow0}\frac{\Delta_{\mathrm{opt}}(t)}{t}
 \ge\liminf_{t\downarrow0}g(\mathsf{M}_t)
 \ge\min_{\mathsf{M}\in\mathfrak{M}_0(\rho)}g(\mathsf{M}),
\]
establishing~\eqref{eq:kappaexpSupp} even when the optimal strategy depends on $t$. This step uses neither self-testing nor the purity of the target.

For $\mathsf{M}\in\mathfrak{M}_0(\rho)$, positivity of $D_{\mathsf{M}}$ and $\operatorname{Tr}(D_{\mathsf{M}}\rho)=0$ imply $D_{\mathsf{M}}\rho=\rho D_{\mathsf{M}}=0$: $\operatorname{Tr}(D_{\mathsf{M}}\rho)=\|\sqrt{D_{\mathsf{M}}}\sqrt{\rho}\|_2^2=0$ gives $\sqrt{D_{\mathsf{M}}}\rho=0$. The terms involving $A$ in $\mathcal{L}(\rho)$ therefore vanish, leaving
\begin{equation}
 g(\mathsf{M})=\sum_{X,a}\operatorname{Tr}\bigl(D_{\mathsf{M}}L_{X,a}\rho L_{X,a}^\dagger\bigr)\ge0,
 \qquad \mathsf{M}\in\mathfrak{M}_0(\rho).
 \label{eq:Sgzero}
\end{equation}
Hence $\Delta_{\mathrm{opt}}(t)=\kappa t+o(t)$, where
\begin{equation}
 \kappa=\min_{\mathsf{M}\in\mathfrak{M}_0(\rho)}\sum_{X,a}\operatorname{Tr}\bigl(D_{\mathsf{M}}L_{X,a}\rho L_{X,a}^\dagger\bigr).
 \label{eq:kappaSupp}
\end{equation}

Every summand in~\eqref{eq:kappaSupp} is nonnegative, and the minimum is attained. Hence $\kappa=0$ if and only if a single strategy attains $\beta_Q$ on the source and on every nonzero normalised leading one-sided error state. Lemma~\ref{thm:commonopt}, applied to $\mathsf{E}_X=\{I\}\cup\{L_{X,a}\}_a$, proves the claimed equivalence.

Finally, the fixed recovery strategy constructed in Lemma~\ref{thm:commonopt} has a deficit operator $D$ satisfying $D\rho=\rho D=0$ and $\operatorname{Tr}(DL_{X,a}\rho L_{X,a}^\dagger)=0$ for every $X$ and $a$. Therefore $\operatorname{Tr}(D\rho_t)=\operatorname{Tr}(DR_t)=O(\|R_t\|_1)$, which proves the final assertion. If $\|R_t\|_1=O(t^2)$, the same fixed strategy yields an $O(t^2)$ deficit.
\end{proof}

Several qualifications clarify the scope of the theorem.

The auxiliary system disappears when the source is prepared by a known local encoding of the pure target. Suppose $\rho=\bigl(\bigotimes_X V_X^{(0)}\bigr)|\phi\rangle\langle\phi|\bigl(\bigotimes_X V_X^{(0)}\bigr)^\dagger$, and suppose the subsystem conditions hold. Purity of $\rho$ forces $\sigma$ to be pure. Local isometries preserve the Schmidt rank across laboratory $X$ and the remaining laboratories. The encoded target has Schmidt rank $K_X$ across this cut, whereas $|\phi\rangle\otimes\sigma$ has Schmidt rank $K_X$ times the Schmidt rank of $\sigma$, which is the rank of $\sigma_X$. Hence every $G_X$ is one-dimensional, and $g^X_{EF}$ is a number. The ranges of $V_X$ and $V_X^{(0)}$ both coincide with the support of the reduced state of $\rho$ in laboratory $X$, so they differ only by a logical unitary. Consequently $V_X^{(0)\dagger}E^\dagger F V_X^{(0)}=c^X_{EF}I_{K_X}$. Conversely, if each known encoding satisfies this ordinary condition, the subsystem conditions hold with one-dimensional extra systems. The errors need not leave the physical state unchanged; they can move it far outside the encoded subspace. The condition says that they do so without irreversibly destroying the distinctions and coherent superpositions between logical states, so a recovery can undo the errors without knowing which logical state was stored.

A product of independent local channels with a diamond-norm remainder of order $t^2$ is included in~\eqref{eq:SdriftSupp}. The first-order term of such a product is the sum of the first-order terms of the individual local channels, and the difference between the product and its first-order expansion is of order $t^2$ in diamond norm, hence of order $t^2$ in the trace norm of its action on the fixed source.

The correction conditions concern the leading irreversible errors $L_{X,a}$, not the entire first-order evolution. The operator $A$ collects the remaining first-order evolution, such as the Hamiltonian and no-jump terms. A coherent logical rotation generated by $A$ need not be corrected to eliminate the linear Bell loss: the terms containing $A$ vanish on every noiselessly optimal strategy. The distinction between a stochastic error and a coherent error matters for this first-order comparison. With fixed ideal CHSH measurements, a stochastic phase flip of probability $p$ on one qubit of an unencoded Bell pair gives deficit $2\sqrt2\,p$, whereas the coherent rotation $e^{-ipZ}$ on one qubit gives deficit $2\sqrt2\sin^2p$. The first deficit is linear in $p$, and the second is quadratic. If the remainder in Eq.~\eqref{eq:propdrift} is $O(t^2)$, the fixed recovery strategy achieves an $O(t^2)$ deficit.

The one-sided nature of the leading errors is essential. A correlated error $Z_A\otimes Z_B$ leaves $|\Phi^+\rangle$ unchanged, although neither unencoded qubit corrects an unknown local phase flip. Likewise, collective dephasing generated by $Z_A+Z_B$ leaves a singlet unchanged, and its CHSH correlations remain maximal. Protection against a correlated disturbance therefore need not imply correction of its individual local components.

The logical spaces in Theorem~\ref{thm:protection} are the supports of the reduced states of the target, so assumption~A1 already requires full rank on those spaces. The correction statement concerns those occupied logical spaces. Assumption~A2 fixes the physical dimension of the source. Appendix~B treats a source chosen separately at each noise strength by taking a limit on the same physical spaces. The theorem concerns the suppression of the deficit relative to weak noise. How large a score can remain at one fixed noise strength is a different quantitative question, answered for one-sided phase noise by Theorem~\ref{thm:exact}.

\setcounter{equation}{0}%
\makeatletter\def\theequation@prefix{B}\makeatother%
\makeatletter
\renewcommand{\theHequation}{B.\arabic{equation}}%
\makeatother

\section{Appendix B: Higher-order protection and coding bounds}
\label{app:coding}

This appendix extends the first-order argument to every fixed order of independent stochastic noise, and then turns the resulting correction conditions into bounds on the number of physical qubits. It treats depolarising noise first, then the packing bound for phase flips, then the identification of the encoding when the number of qubits is the smallest one that protects the CHSH score to a given order, and finally the explicit repetition and five-qubit strategies used for CHSH and for the Magic Square game. This is the order in which these results appear in the main text.

For independent stochastic noise, the argument of Appendix~A extends to every fixed order in the error probability. The key observation is that an error pattern of weight $w$ occurs with probability $\Theta(p^w)$. A deficit $o(p^r)$ therefore forces the limiting strategy to be optimal on every error pattern of weight at most $r$.

For independent phase flips of probability $p$, or independent stochastic Pauli noise in which each non-identity Pauli has probability $\Theta(p)$, write $\Delta_{\mathrm{opt}}(p)$ for the optimal Bell deficit of a fixed finite-dimensional source. Every error pattern of weight $w$ occurs with probability $\Theta(p^w)$. For independent phase flips, a pattern $s$ of weight $|s|$ has probability $p^{|s|}(1-p)^{n-|s|}$. The noisy state is the average of the states produced by the individual error patterns, weighted by these probabilities.

\begin{proof}[Proof of Corollary~\ref{cor:allorders}]
Let $e$ label an error pattern, $P_p(e)$ its probability, and $U_e$ its corresponding phase-flip or Pauli operator. For a source $\rho$ and measurement strategy $\mathsf{M}$, write $\delta_e(\rho,\mathsf{M})=\operatorname{Tr}(D_{\mathsf{M}}U_e\rho U_e^\dagger)\ge0$. The noisy deficit of that strategy is $\sum_e P_p(e)\delta_e(\rho,\mathsf{M})$.

Suppose first that $\Delta_{\mathrm{opt}}(p)=o(p^r)$. We allow the source $\rho_p$ as well as the optimal strategy $\mathsf{M}_p$ to depend on $p$, keeping the physical spaces fixed. For any sequence $p_k\downarrow0$, compactness gives a subsequence along which $(\rho_{p_k},\mathsf{M}_{p_k})\longrightarrow(\rho_0,\mathsf{M}_0)$. For every error pattern of weight $w\le r$, nonnegativity of the branch deficits gives
\[
 0\le\delta_e(\rho_{p_k},\mathsf{M}_{p_k})
 \le\frac{\Delta_{\mathrm{opt}}(p_k)}{P_{p_k}(e)}
 =o(p_k^{r-w}),
\]
because independence implies $P_{p_k}(e)=\Theta(p_k^w)$ for every fixed pattern $e$ of total weight $w$, irrespective of how its errors are distributed among the laboratories. Thus $\delta_e(\rho_0,\mathsf{M}_0)=0$ for every such pattern. In particular, $\mathsf{M}_0$ attains $\beta_Q$ on $\rho_0$ and on every one-sided error state of weight at most $r$. Lemma~\ref{thm:commonopt} gives the subsystem decomposition~\eqref{eq:targetsubsystem} and the correction conditions~\eqref{eq:propsubKL} for all designated local errors of weight at most $r$.

Conversely, suppose a fixed source satisfies these conditions. Lemma~\ref{thm:commonopt} supplies fixed local recoveries attaining $\beta_Q$ on every product of designated local errors. Every remaining pattern has weight at least $r+1$ in some laboratory and therefore total probability $O(p^{r+1})$. Since the branch deficits are bounded, the recovered deficit is $O(p^{r+1})$.
\end{proof}

For a fixed source this proves the equivalence in Corollary~\ref{cor:allorders}. For noise-dependent sources the necessity argument applies to every limit point, so optimising the preparation separately at each noise strength cannot evade the resulting physical-qubit bounds.

A useful consequence, employed throughout this appendix, is that a correctable subsystem always contains an ordinary subspace code of the same logical dimension. Indeed, for any unit vector $|g\rangle\in G_X$, the map $V_g|\psi\rangle=V_X(|\psi\rangle\otimes|g\rangle)$ satisfies
\begin{equation}
 V_g^\dagger E^\dagger F V_g=\langle g|g^X_{EF}|g\rangle I_{K_X}.
 \label{eq:Bgauge}
\end{equation}
Thus any lower bound on the size of a subspace code also applies to the subsystem codes obtained here.

We first consider independent depolarising noise, Eq.~\eqref{eq:depolarising}. Let $d_{\max}(n)$ be the largest distance of an $n$-qubit code encoding one logical qubit, including degenerate, nonadditive and subsystem codes. By the gauge-fixing argument above, allowing subsystem encodings does not increase the largest correctable error weight. Under independent depolarising noise, let $\alpha_n$ be the largest natural number $a$ such that $2\sqrt2-S_{n,\mathrm{dep}}^\star(p)=O(p^a)$.

\begin{theorem}
\label{thm:exponent-supp}
Under independent depolarising noise, let $r_{\max}(n)=\lfloor(d_{\max}(n)-1)/2\rfloor$. Then the optimal CHSH deficit satisfies
\begin{equation}
 2\sqrt2-S^\star_{n,\mathrm{dep}}(p)=\Theta\!\left(p^{r_{\max}(n)+1}\right)
 \qquad(p\downarrow0),
\end{equation}
and in particular $\alpha_n=1+r_{\max}(n)$. Consequently, a deficit $O(p^{r+1})$ requires $n\ge4r+1$.
\end{theorem}

\begin{proof}
Write $t=r_{\max}(n)$. A code of distance $d_{\max}(n)$ corrects every Pauli error of weight at most $t$, because correction of all errors of weight at most $t$ is equivalent to distance at least $2t+1$, and $d_{\max}(n)\ge2t+1$ by the definition of $t$. Applying this code in both laboratories and measuring the recovered logical Bell pair gives a deficit $O(p^{t+1})$, since an uncorrected event requires at least $t+1$ physical errors. This also covers $t=0$, in which no error is corrected and the deficit is $O(p)$.

For the converse, suppose that along some sequence $p_k\downarrow0$ the optimal deficit were $o(p_k^{t+1})$. The compactness argument in the proof of Corollary~\ref{cor:allorders} would then produce a limiting source correcting every local Pauli error of weight at most $t+1$. Fixing a gauge state via~\eqref{eq:Bgauge} would yield a subspace code of distance at least $2t+3$. The definition of $t$ gives $d_{\max}(n)\le2t+2$, a contradiction. Hence
\[
 \liminf_{p\downarrow0}\frac{2\sqrt2-S_{n,\mathrm{dep}}^\star(p)}{p^{t+1}}>0.
\]
Together with the achievable upper bound, this proves the claimed scaling.

Finally, achieving a deficit $O(p^{r+1})$ requires the optimal deficit, which is $\Theta(p^{t+1})$, to vanish at least as fast as $p^{r+1}$. Hence $t\ge r$, so $d_{\max}(n)\ge2r+1$. The quantum Singleton bound $n\ge2(d-1)+1$ for a code encoding one logical qubit~\cite{KnillLaflamme1997,Grassl2022} then gives $n\ge2(d_{\max}(n)-1)+1\ge4r+1$.
\end{proof}

\begin{proof}[Proof of Theorem~\ref{thm:five}]
The optimal deficit is $\Theta(p^{r_{\max}(n)+1})$. The condition $2\sqrt2-S_{n,\mathrm{dep}}^\star(p)=o(p)$ is therefore equivalent to $r_{\max}(n)\ge1$, that is, to the existence of an $n$-qubit encoding of one logical qubit that corrects every single-qubit Pauli error. By Theorem~\ref{thm:exponent-supp} with $r=1$, this requires $n\ge5$. Conversely, the five-qubit code~\cite{Laflamme1996,Bennett1996QECC} corrects every such error, yielding a deficit $O(p^2)$. Additional physical qubits may be ignored. Thus five physical qubits per noisy laboratory are necessary and sufficient.
\end{proof}

This threshold concerns noise during storage, with ideal local processing afterwards. It is not a fault-tolerance threshold that includes faults in preparation, recovery and measurement.

For independent phase flips, the restriction to a single error axis permits smaller encodings. We first establish a packing bound that includes degenerate codes.

\newtheorem*{lemmastar}{Lemma}
\begin{lemmastar}[Phase-flip packing bound]
A $K$-dimensional code on $m$ qubits correcting $\{I,Z_1,\ldots,Z_m\}$ satisfies $K(m+1)\le2^m$. The bound applies to arbitrary subspace codes, including degenerate and nonstabiliser codes.
\end{lemmastar}

\begin{proof}
Let $V:\mathbb{C}^K\to(\mathbb{C}^2)^{\otimes m}$ be the encoding isometry and write $E_0=I$, $E_i=Z_i$. The correction conditions give $V^\dagger E_i^\dagger E_jV=M_{ij}I_K$. Set $r=\operatorname{rank}M$ and $P=VV^\dagger$. The count allows $r<m+1$, so it includes degenerate codes, for which distinct errors can have the same action on the code. For a computational basis vector labelled by $z\in\{\pm1\}^m$, define $f(z)=(1,z_1,\ldots,z_m)^{\mathsf T}$ and $\mathcal{X}=\{z:\langle z|P|z\rangle>0\}$. Thus $\mathcal{X}$ is the set of computational strings that appear in the code, and $f(z)$ records the eigenvalues of the designated errors on $|z\rangle$. Taking the trace of the correction conditions yields $KM_{ij}=\operatorname{Tr}(P E_i^\dagger E_j)$. Each designated error is diagonal in the computational basis, so
\[
 M=\sum_{z\in\mathcal{X}}w_z f(z)f(z)^{\mathsf T},
 \qquad
 w_z=\frac{\langle z|P|z\rangle}{K}>0.
\]
Consequently, $r$ is the dimension of the span of the vectors $f(z)$. Every $f(z)$ has first coordinate $1$, so the affine hull of these vectors has dimension $r-1$, and $\mathcal{X}$ has affine dimension $r-1$. An affine subspace of dimension $d$ in $\mathbb{R}^m$ meets $\{\pm1\}^m$ in at most $2^d$ points: the linear space parallel to the affine subspace has dimension $d$, so there are $d$ coordinates on which the dual basis separates points of that linear space, and the projection onto those $d$ coordinates is injective on the affine subspace and lands in $\{\pm1\}^d$. Hence $|\mathcal{X}|\le2^{r-1}$.

On the other hand, diagonalising $M$ yields $r$ linear combinations $F_\alpha$ of the errors with $V^\dagger F_\alpha^\dagger F_\beta V=\mu_\alpha\delta_{\alpha\beta}I_K$ and $\mu_\alpha>0$. The images $F_\alpha V$ are injective, because $(F_\alpha V)^\dagger(F_\alpha V)=\mu_\alpha I_K$, and they are mutually orthogonal, so they are mutually orthogonal $K$-dimensional subspaces. Since all these errors are diagonal, their images lie in the span of $\{|z\rangle:z\in\mathcal{X}\}$. Thus $Kr\le|\mathcal{X}|\le2^{r-1}$. The function $2^{r-1}/r$ is nondecreasing on the positive integers and $r\le m+1$. Therefore $K\le2^{r-1}/r\le2^m/(m+1)$, as claimed.
\end{proof}

For CHSH, $K=2$, so at least three physical qubits are required to correct one phase flip: $2\times3=6>4$ forbids two qubits, and three qubits saturate the bound, $2\times4=8$. For the Magic Square game, $K=4$, so at least five physical qubits are required: $4\times5=20>16$ forbids four qubits, and five qubits are first permitted by $4\times6=24\le32$. The explicit constructions below attain both bounds. Together with Theorem~\ref{thm:five}, these results give Table~\ref{tab:minima}.

\begin{table*}[t]
\centering
\caption{\label{tab:minima}
Minimum physical qubits per noisy laboratory that eliminate the linear loss of an optimal Bell score: three for CHSH under independent phase flips; five for the Magic Square under independent phase flips (correction of one phase flip); five for CHSH under independent depolarising noise.}
\begin{tabular}{lcc}
\toprule
Task and noise & Physical qubits & Reference \\
\midrule
CHSH, independent phase flips & $3$ & repetition code \\
Magic Square, independent phase flips & $5$ & phase-flip packing \\
CHSH, independent depolarising noise & $5$ & Singleton bound \\
\bottomrule
\end{tabular}
\end{table*}

The minimum-size phase-flip encoding has a stronger property: the correction conditions uniquely determine its code space, up to transformations commuting with the noise and a choice of logical basis. Let $n=2r+1$. Each laboratory holds $n$ physical qubits undergoing independent phase flips of probability $p\in(0,1/2]$. No noiseless system bypasses the noise. Let $S_{n,\mathrm{ph}}^{\star(2)}(p)$ be the supremum of the CHSH value over finite-dimensional strategies on these $2n$ memory qubits under this two-sided phase-flip noise. The superscript $(2)$ records that both laboratories are noisy, and the subscript $\mathrm{ph}$ records phase-flip noise.

\begin{proposition}[Minimum-size rigidity]
\label{prop:rigidity}
Correcting all phase flips of weight at most $r$ on a logical qubit requires at least $n=2r+1$ physical qubits.

At equality, every such subsystem encoding has a one-dimensional auxiliary space and is equivalent to the phase-flip repetition encoding
\[
 |0_L\rangle=|+\rangle^{\otimes n},\qquad |1_L\rangle=|-\rangle^{\otimes n},
\]
up to a logical basis change and a physical unitary diagonal in the computational basis.

Consequently, for two-sided independent phase flips on $n=2r+1$ qubits per laboratory, every limit point of a family of sources achieving CHSH deficit $o(p^r)$ is a maximally entangled logical pair with these local encodings.
\end{proposition}

\begin{proof}
The higher-order argument above gives embeddings $V_X:\mathbb{C}^2\otimes G_X\to(\mathbb{C}^2)^{\otimes n}$ satisfying the subsystem correction conditions for every phase-flip operator of weight at most $r$. Write $Z^s$ for the product of $Z$ operators on the qubits indicated by a string $s$, and write $|s|$ for the weight of that string. Every phase operator $Z^s$ of weight at most $2r$ can be written as $E^\dagger F$ with $E$ and $F$ of weight at most $r$: split the support of $Z^s$ into two disjoint sets, each of size at most $r$. Since $Z^s$ is Hermitian, the correction conditions therefore imply $V^\dagger Z^s V=I_2\otimes g_s$ for $|s|\le2r$.

If $n\le2r$, this applies to every phase operator. The phase operators span the algebra of operators diagonal in the computational basis. Fourier inversion,
\begin{equation}
 |x\rangle\langle x|=2^{-n}\sum_{s\in\{0,1\}^n}(-1)^{x\cdot s}Z^s,
\end{equation}
would then give $V^\dagger|x\rangle\langle x|V=I_2\otimes h_x$ for every $x$. The left-hand side has rank at most one, because $|x\rangle\langle x|$ has rank one. The operator $h_x$ is positive semidefinite, so the right-hand side has rank $2\operatorname{rank}(h_x)$, which is even. Both sides therefore vanish for every $x$, and summing over $x$ gives $V^\dagger V=0$, contradicting $V^\dagger V=I$. Hence $n\ge2r+1$.

Now let $n=2r+1$. First consider a subspace encoding $V:\mathbb{C}^2\to(\mathbb{C}^2)^{\otimes n}$. Every string $s\neq\mathbf{1}$ has weight at most $2r$, where $\mathbf{1}$ is the all-ones string, so the correction conditions constrain every phase operator except $Z^{\otimes n}$. Write $A_x:=V^\dagger|x\rangle\langle x|V$. Fourier inversion therefore gives
\[
 A_x=2^{-n}\sum_{s\neq\mathbf{1}}(-1)^{x\cdot s}\lambda_s I_2+2^{-n}(-1)^{|x|}V^\dagger Z^{\mathbf{1}}V,
\]
because $x\cdot\mathbf{1}=|x|$ modulo $2$. Decomposing the Hermitian operator $V^\dagger Z^{\mathbf{1}}V$ into a multiple of the identity and a traceless part, we obtain
\begin{equation}
 A_x=a_x I_2+(-1)^{|x|}H,
\end{equation}
where $H$ is a fixed traceless Hermitian operator on $\mathbb{C}^2$, independent of $x$, and $a_x$ is real.

Let the eigenvalues of $H$ be $\pm h$, with $h=\|H\|_\infty\ge0$. Since $A_x$ is positive semidefinite and has rank at most one, its eigenvalues $a_x\pm h$ force $a_x=h$ for every $x$. Summing over $x$ and using $\sum_x A_x=I_2$ and $\sum_x(-1)^{|x|}=0$ gives $2^n h=1$, so $h=2^{-n}$. Thus
\[
 A_x=2^{-n}\bigl(I_2+(-1)^{|x|}U\bigr),
 \qquad U=2^n H,
\]
where $U$ is a traceless Hermitian unitary. In the eigenbasis of $U$, the operator $U$ has eigenvalues $+1$ and $-1$. For even $|x|$, $A_x$ is $2^{1-n}$ times the projector onto the $+1$ eigenspace, and for odd $|x|$ it is $2^{1-n}$ times the projector onto the $-1$ eigenspace. Let $|0\rangle$ and $|1\rangle$ be these eigenvectors, and write $|0_L\rangle=V|0\rangle$ and $|1_L\rangle=V|1\rangle$. Then $|0_L\rangle$ is supported on the even-parity strings and $|1_L\rangle$ on the odd-parity strings, and $|\langle x|0_L\rangle|^2=2^{1-n}$ for every even $x$, and likewise for $|1_L\rangle$ on the odd strings. The two logical codewords therefore have uniform modulus on the even- and odd-parity strings, respectively, and vanish elsewhere. A diagonal physical unitary removes their phases, giving
\begin{align*}
 |0_L\rangle&=2^{(1-n)/2}\sum_{|x|\ \mathrm{even}}|x\rangle,\\
 |1_L\rangle&=2^{(1-n)/2}\sum_{|x|\ \mathrm{odd}}|x\rangle.
\end{align*}
Their normalised sum and difference are precisely $|+\rangle^{\otimes n}$ and $|-\rangle^{\otimes n}$, which is the phase-flip repetition code, up to the logical basis change that exchanges the computational and Hadamard descriptions.

It remains to exclude a nontrivial auxiliary subsystem. For any unit gauge vector $|g\rangle$, the subspace encoding $V_g$ of~\eqref{eq:Bgauge} obeys the classification just proved. In particular,
\[
 V_g^\dagger Z^s V_g=0
 \qquad(0<|s|<n),
\]
since this identity holds for the repetition encoding and is invariant under diagonal physical unitaries and logical basis changes. For the repetition encoding, $Z^s|+\rangle^{\otimes n}$ and $Z^s|-\rangle^{\otimes n}$ are $X$-basis product states whose labels are $s$ and $s\oplus\mathbf{1}$, both different from $0^n$ and $1^n$ when $0<|s|<n$, so both are orthogonal to the code. As the identity holds for every $g$, polarisation gives $V^\dagger Z^s V=0$ for $0<|s|<n$. Indeed, for operators on a complex Hilbert space, the matrix elements of $V^\dagger Z^s V$ between vectors with auxiliary components $|g\rangle$ and $|g'\rangle$ are recovered from the diagonal compressions on the gauge vectors $|g\rangle+i^k|g'\rangle$, $k=0,1,2,3$.

The images $Z^e V(\mathbb{C}^2\otimes G)$ for $|e|\le r$ are therefore mutually orthogonal. If $e\neq f$ are two such patterns, then $0<|e\oplus f|\le2r<n$, so the images of $Z^e$ and $Z^f$ are orthogonal because $V^\dagger Z^e Z^f V=V^\dagger Z^{e\oplus f}V=0$. There are $\sum_{j=0}^r\binom{n}{j}=2^{n-1}$ such images, because $n=2r+1$, and each has dimension $2\dim G$, because $Z^e$ is unitary. Hence $2^{n-1}(2\dim G)\le2^n$, so $\dim G=1$.

The final assertion follows from Corollary~\ref{cor:allorders} and the limit-point argument at the beginning of this appendix when $r\ge 1$: a deficit $o(p^r)$ forces every limit point to satisfy the correction conditions for all phase flips of weight at most $r$, and the classification then identifies the encoding. For $r=0$, the same conclusion follows directly from compactness and noiseless CHSH self-testing: a deficit $o(1)$ forces every limiting strategy to attain the CHSH maximum, and a single physical qubit cannot contain a nontrivial auxiliary subsystem alongside the logical qubit.
\end{proof}

The rigidity of the minimum-size encoding also fixes the leading coefficient of the optimal CHSH deficit when both laboratories undergo independent phase flips.

\begin{proposition}[Optimal two-sided phase-flip deficit]
\label{prop:twosided}
Let $n=2r+1$, and let $S_{n,\mathrm{ph}}^{\star(2)}(p)$ be the largest CHSH score obtainable when all $n$ qubits in each laboratory undergo independent phase flips of probability $p$. Then
\begin{equation}
\begin{aligned}
 2\sqrt2-S_{n,\mathrm{ph}}^{\star(2)}(p)
 &=4\sqrt2\binom n{r+1}p^{r+1}\\
 &\quad+o(p^{r+1}).
\end{aligned}
\end{equation}
\end{proposition}

The optimal coefficients begin $4\sqrt2$, $12\sqrt2$, $40\sqrt2$, $140\sqrt2$, $504\sqrt2$ for $n=1,3,5,7,9$. These are the values of $4\sqrt2\binom{n}{(n+1)/2}$.

\begin{proof}
The repetition encoding with majority recovery corrects every local pattern of weight at most $r$. It therefore achieves a deficit $O(p^{r+1})$. We show that the coefficient of this strategy cannot be improved.

Choose a sequence $p_k\downarrow0$ realising the limit inferior of the optimal deficit divided by $p^{r+1}$, and choose sources and measurements whose deficits differ from the optimum by $o(p_k^{r+1})$. By compactness, pass to a subsequence along which the sources and measurements converge. Proposition~\ref{prop:rigidity} identifies the limiting source as a repetition-encoded logical Bell pair, up to a logical basis change and a physical unitary diagonal in the computational basis. Moreover, the limiting measurements attain the CHSH maximum on every one-sided error branch of weight at most $r$.

Consider a pattern $s$ of weight $r$ in one laboratory. Its complement $\bar s$ has weight $r+1$ and occupies the same error space, since $Z^{\bar s}V=Z^s VU$, where $U$ is a traceless Hermitian logical unitary. For the standard repetition encoding, $Z^{\otimes n}$ exchanges $|0_L\rangle$ and $|1_L\rangle$, so $U$ is the logical bit flip.

Compressing the limiting measurements to the correctable error image $Z^s V\mathbb{C}^2$ and the other laboratory's code space gives a two-qubit CHSH strategy attaining $2\sqrt2$. Saturation of Tsirelson's bound on that branch forces the compressed observables to be the ideal logical CHSH observables there, up to local bases. In suitable local bases the shared state is $|\Phi^+\rangle$ and the CHSH operator is $B_{\mathrm{id}}=\sqrt2(X\otimes X+Z\otimes Z)$. Write $U=u_x X+u_y Y+u_z Z$, with $u_x^2+u_y^2+u_z^2=1$. The complementary branch then has CHSH value
\begin{align}
 S_U
 &=\langle\Phi^+|(U\otimes I)B_{\mathrm{id}}(U\otimes I)|\Phi^+\rangle\nonumber\\
 &=-2\sqrt2\,u_y^2\le0.
 \label{eq:Bcomplement}
\end{align}
For example, if $U=Y$, then $S_U=-2\sqrt2$; if $U=X$ or $U=Z$, the two correlations cancel and $S_U=0$. Equivalently, $\langle\Phi^+|(U\otimes I)|\Phi^+\rangle=\tfrac12\operatorname{Tr}U=0$, so the flipped state is orthogonal to $|\Phi^+\rangle$, and $B_{\mathrm{id}}$ is negative semidefinite on the orthogonal complement of $|\Phi^+\rangle$. Thus every such complementary branch has limiting deficit at least $2\sqrt2$.

There are $2\binom n{r+1}$ one-sided patterns of weight $r+1$, because the pattern may occur in either laboratory. Each is the complement of a pattern of weight $r$, and each occurs, on the branch where the other laboratory is noiseless, with probability $p^{r+1}(1-p)^{2n-r-1}=p^{r+1}+O(p^{r+2})$. All other branch deficits are nonnegative. Consequently,
\[
 \liminf_{p\downarrow0}\frac{2\sqrt2-S_{n,\mathrm{ph}}^{\star(2)}(p)}{p^{r+1}}
 \ge4\sqrt2\binom n{r+1}.
\]

For the matching upper bound, use the repetition code with majority correction and ideal logical CHSH measurements. A pattern of weight at most $r$ is corrected. Each weight-$(r+1)$ pattern is decoded as its complement and leaves the logical error $X_L=Z^{\otimes n}$, which lies in the CHSH measurement plane and hence gives $S_U=0$ in Eq.~\eqref{eq:Bcomplement}, so the branch deficit is $2\sqrt2$. Patterns of higher weight, and patterns in which both laboratories have uncorrected errors, have total probability $O(p^{r+2})$. This attains the claimed coefficient.
\end{proof}

Equation~\eqref{eq:Bcomplement} also constrains the measurement plane. Writing $d_X^2$ for the squared component of the laboratory-$X$ complementary logical error outside $\operatorname{span}\{X,Z\}$, one has $d_X^2=u_y^2$ and $\delta_U=2\sqrt2(1+d_X^2)$. Here the logical CHSH frame in each laboratory is fixed by the noiseless maximal strategy: maximality on each correctable one-sided branch fixes its compressed observables relative to the same opposite-side observables. Thus attaining the optimal coefficient requires $d_A=d_B=0$, because a positive value of $d_A$ or $d_B$ would raise the contribution of the corresponding complementary branches above $2\sqrt2$. If the leading coefficient is within a factor $1+\varepsilon$ of the optimum, the same comparison gives $d_A^2+d_B^2\le2\varepsilon$.

For completeness, we describe the minimum-size constructions entering Table~\ref{tab:minima}.

For CHSH under independent phase flips, the three-qubit repetition code is stabilised by $X_1X_2$ and $X_2X_3$, with logical operators $Z_L=X_1$ and $X_L=Z_1Z_2Z_3$. Indeed, $X_1|+++\rangle=|+++\rangle$ and $X_1|---\rangle=-|---\rangle$, while $Z_1Z_2Z_3$ exchanges $|+++\rangle$ and $|---\rangle$. The stabiliser outcomes identify every single phase flip. The local recovery reads those eigenvalues, corrects the indicated phase flips, and uses the ideal CHSH observables on the logical qubit. Majority recovery leaves a logical $X_L$ precisely when at least two physical phase flips occur, with probability $q=3p^2(1-p)+p^3=3p^2-2p^3$. With ideal logical CHSH measurements, the score is $2\sqrt2$ when both laboratories experience the same logical error, because $X\otimes X|\Phi^+\rangle=|\Phi^+\rangle$, and zero when exactly one laboratory carries logical $X_L$. Thus
\[
 2\sqrt2-S_{3,\mathrm{rep}}^{(2)}(p)=4\sqrt2\,q(1-q)=12\sqrt2\,p^2+O(p^3),
\]
attaining the optimum of Proposition~\ref{prop:twosided}.

For the Magic Square game, two logical qubits are encoded into five physical qubits using the $X$-basis strings $00000$, $11100$, $10011$ and $01111$, in the order $|00_L\rangle$, $|01_L\rangle$, $|10_L\rangle$, $|11_L\rangle$, respectively. Here $|0\rangle_X=|+\rangle$ and $|1\rangle_X=|-\rangle$.

A phase flip adds the corresponding binary error pattern to the $X$-basis label, because $Z|+\rangle=|-\rangle$ and $Z|-\rangle=|+\rangle$. The three parity checks
\[
 s_1=e_4+e_5,\qquad s_2=e_2+e_3,\qquad s_3=e_1+e_3+e_5
\]
are measured by $X_4X_5$, $X_2X_3$ and $X_1X_3X_5$, respectively, with addition modulo two, in the sense that the measured eigenvalue is $(-1)^{s_i}$. The four labels of the code all have even parity for each of these three checks, so the identity has syndrome $(0,0,0)$. The five single phase flips have distinct syndromes:
\begin{equation}
\begin{aligned}
  Z_1&:\ (0,0,1),&
  Z_2&:\ (0,1,0),&
  Z_3&:\ (0,1,1),\\
  Z_4&:\ (1,0,0),&
  Z_5&:\ (1,0,1).
\end{aligned}
\end{equation}
They are distinct and nonzero, so all single phase flips are correctable. The six syndromes of the identity and the five single phase flips each contain one minimum-weight error, which the recovery applies.

On the remaining syndromes $(1,1,0)$ and $(1,1,1)$ the decoder applies the weight-two corrections $00101$ and $00110$, respectively. These syndromes contain the weight-two pairs $00101,01010$ and $00110,01001$, and the other member of each pair differs by the codeword $01111$, which acts as $X_1X_2$. Explicitly, $01010\oplus01111=00101$ and $01001\oplus01111=00110$. The residual logical errors for all weight-two patterns are
\begin{center}
\begin{tabular}{lc}
\toprule
Physical error patterns & Residual logical error\\
\midrule
$11000,\ 01100,\ 10100$ & $X_2$\\
$10010,\ 10001,\ 00011$ & $X_1$\\
$00101,\ 00110$ & $I$\\
$01010,\ 01001$ & $X_1X_2$\\
\bottomrule
\end{tabular}
\end{center}
For example, $01100$ has the same syndrome as $Z_1$, and $01100\oplus10000=11100$, which is the codeword acting as $X_2$. The other entries are checked in the same way, by subtracting the correction applied on that syndrome and identifying the resulting codeword.

In the Magic Square game, Alice measures a row and Bob a column of
\begin{equation}
\begin{array}{ccc}
  I\otimes Z & Z\otimes I & Z\otimes Z \\
  X\otimes I & I\otimes X & X\otimes X \\
  -X\otimes Z & -Z\otimes X & Y\otimes Y,
\end{array}
\end{equation}
and the game is won when the outcomes in the intersection cell agree. On two perfect Bell pairs every intersection correlation is $+1$ and the winning probability is $\omega=1$. For each of $X_1$, $X_2$ and $X_1X_2$, five of the nine intersection correlations remain $+1$ and four become $-1$, so the winning probability is $5/9$. On an ambiguous syndrome the two weight-two errors are equally likely at leading order, one is corrected and one leaves $X_1X_2$, so the conditional winning probability is $\tfrac12(1+\tfrac59)=\tfrac79$.

For each laboratory, six weight-two patterns have single-error syndromes and leave a residual logical $X_1$ or $X_2$. Of the four remaining weight-two patterns, two are corrected and two leave $X_1X_2$. Thus eight patterns per laboratory contribute a deficit $4/9$ each. Each such pattern has probability $p^2(1-p)^3=p^2+O(p^3)$. A single phase flip on each party is corrected on both sides, so it does not contribute at order $p^2$. Patterns of weight three or more have probability $O(p^3)$. Therefore
\begin{equation}
  1-\omega_5(p)=2\times8\times\tfrac49\,p^2+O(p^3)=\tfrac{64}{9}\,p^2+O(p^3).
\end{equation}
The coefficient $64/9$ is that of this recovery rule.

\setcounter{equation}{0}%
\makeatletter\def\theequation@prefix{C}\makeatother%
\makeatletter
\renewcommand{\theHequation}{C.\arabic{equation}}%
\makeatother

\section{Appendix C: The exact one-sided dephasing optimum}
\label{app:onesided}

This appendix proves Theorem~\ref{thm:exact}. The upper bound rests on a simple property of the phase-error ensemble. Although the physical error probabilities are not uniform, averaging the error states uniformly produces complete dephasing and hence a separable state. We first establish a general CHSH bound for any ensemble with this property. The argument converts the separability constraint into a pairing of the ensemble probabilities, and the optimal pairing matches the largest probabilities with the smallest. The lower bound is the explicit repetition strategy of the main text. The same pairing also treats correlated dephasing, and the exact formula determines the leading coefficients and the strict improvement with the number of qubits.

It also records the extension to non-identical phase-flip probabilities $p_i\in[0,1/2]$, with $P_s=\prod_i p_i^{s_i}(1-p_i)^{1-s_i}$. Bob is noiseless and finite-dimensional; Alice's $n$ qubits undergo the phase flips; measurements are local; no communication or postselection is allowed.

\begin{lemma}[Pairing upper bound]
\label{lem:pairing}
Let $\{\rho_s\}_{s\in\{0,1\}^n}$ be bipartite states whose uniform average $2^{-n}\sum_s\rho_s$ is separable, and let a single CHSH strategy, with Bell operator $B$, be applied to every state of the ensemble. If the weights $P_s\ge0$ are arranged in nonincreasing order as $P_{(1)}\ge\cdots\ge P_{(2^n)}$, then
\begin{equation}
 \sum_s P_s\operatorname{Tr}(B\rho_s)
 \le
 2\sqrt2\sum_{i=1}^{2^{n-1}}\sqrt{P_{(i)}^2+P_{(2^n+1-i)}^2}.
 \label{eq:Cpairing}
\end{equation}
\end{lemma}

\begin{proof}
By a local Naimark dilation, the binary measurements may be taken projective: a binary POVM on a system can be realised by a projective measurement on that system tensored with a local ancilla, and the ancilla can be included in the local space. Jordan's lemma then decomposes the local spaces into invariant subspaces of dimension at most two, and the CHSH operator into corresponding blocks $B_j$, because each local observable preserves the local blocks.

A block in which one party has a one-dimensional space has CHSH value at most $2$, because one of the two observables is then a number of modulus at most one. Consider a two-qubit block on which both local measurement pairs are noncommuting projective reflections. Each such reflection is traceless, so the block CHSH operator has the form
\[
 B_j=\sum_{\alpha,\beta=1}^{3}T_{\alpha\beta}\,\sigma_\alpha\otimes\sigma_\beta,
\]
where
\[
 T=\mathbf a_0(\mathbf b_0+\mathbf b_1)^{\mathsf T}+\mathbf a_1(\mathbf b_0-\mathbf b_1)^{\mathsf T}
\]
and $\mathbf a_x$, $\mathbf b_y$ are the unit Bloch vectors of the local observables. The vectors $\mathbf b_0+\mathbf b_1$ and $\mathbf b_0-\mathbf b_1$ are orthogonal, and the coefficient vectors $\mathbf a_0$ and $\mathbf a_1$ are unit vectors, so
\[
 \|T\|_{\mathrm F}^2=\|\mathbf b_0+\mathbf b_1\|^2+\|\mathbf b_0-\mathbf b_1\|^2=4.
\]
In particular, $\operatorname{rank}T\le 2$. A singular-value decomposition of $T$ may be chosen with proper rotations, because the third singular value vanishes and the corresponding singular vectors may be reversed without changing $T$. These rotations are implemented by local unitaries, and a further local rotation aligns the two nonzero singular directions with the $x$ and $z$ axes. Thus, in suitable local bases,
\[
 B_j=t_1 X\otimes X+t_2 Z\otimes Z,
 \qquad t_1\ge t_2\ge 0,\quad t_1^2+t_2^2=4.
\]
This operator is diagonal in the Bell basis, with eigenvalues $t_1+t_2$, $t_1-t_2$, $-(t_1-t_2)$ and $-(t_1+t_2)$. Hence the spectrum is $\{\lambda_j,\mu_j,-\mu_j,-\lambda_j\}$, where $\lambda_j=t_1+t_2$ and $\mu_j=t_1-t_2$, so that $\lambda_j\ge\mu_j\ge 0$ and $\lambda_j^2+\mu_j^2=8$. The highest eigenvalue belongs to $(|00\rangle+|11\rangle)/\sqrt{2}$, so a highest eigenvector may be chosen maximally entangled. Writing $\Phi_j$ for its projector and $\Pi_j$ for the block projector, we have
\[
 B_j\preceq\lambda_j\Phi_j+\mu_j(\Pi_j-\Phi_j),
\]
because the eigenvalue on $\Phi_j$ is $\lambda_j$, and the restriction of $B_j$ to the orthogonal complement of $\Phi_j$ inside the block is dominated by $\mu_j$. Define $a_{js}=\operatorname{Tr}(\Phi_j\rho_s)$ and $b_{js}=\operatorname{Tr}[(\Pi_j-\Phi_j)\rho_s]$. The CHSH value $S=\sum_s P_s\operatorname{Tr}(B\rho_s)$ therefore satisfies
\begin{equation}
 S\le\sum_{j,s}P_s(\lambda_j a_{js}+\mu_j b_{js}).
 \label{eq:Cspectral}
\end{equation}

The uniform average is separable, and projection onto a product of local subspaces preserves separability. A separable two-qubit state has overlap at most $1/2$ with a maximally entangled state, so its overlap with $\Phi_j$ is at most half the weight of that block. Equivalently,
\begin{equation}
 \sum_s a_{js}\le\sum_s b_{js}.
 \label{eq:Ccapacity}
\end{equation}
Blocks with a one-dimensional local space contribute at most $2$ and are included by setting $\lambda_j=\mu_j=2$ and splitting their occupation equally between $a_{js}$ and $b_{js}$. The same inclusion applies to a two-qubit block on which either local measurement pair commutes. In that case the two observables of the commuting party are simultaneously diagonalisable. In each joint eigenspace both observables take the values $\pm 1$, and the CHSH combination reduces to $\pm 2$ times one observable of the other party, so the sector CHSH value is at most $2$. Then $\lambda_j^2+\mu_j^2=8$ still holds, and the block contribution is at most $2$ times its weight.

We next convert~\eqref{eq:Ccapacity} into a pairing constraint. Since $\lambda_j\ge\mu_j$, we may transfer weight from $b_{js}$ to $a_{js}$ until their totals agree, without decreasing the upper bound or changing $a_{js}+b_{js}$. This transfer is a relaxation of the optimisation, used only to enlarge the upper bound. Explicitly, write $A_j=\sum_s a_{js}$ and $B_j^{\mathrm{tot}}=\sum_s b_{js}$. If $B_j^{\mathrm{tot}}=0$, then $A_j=0$ and the block contributes nothing. If $B_j^{\mathrm{tot}}>0$, replace
\[
 a_{js}\mapsto a_{js}+\gamma_j b_{js},
 \qquad
 b_{js}\mapsto(1-\gamma_j)b_{js},
\]
where $\gamma_j=(B_j^{\mathrm{tot}}-A_j)/(2B_j^{\mathrm{tot}})$. Since $A_j\le B_j^{\mathrm{tot}}$, one has $0\le\gamma_j\le1/2$, so the new weights are nonnegative, the two new totals are equal, and $a_{js}+b_{js}$ is unchanged for every pattern. The change in the block contribution is $(\lambda_j-\mu_j)\gamma_j\sum_s P_s b_{js}\ge0$.

The adjusted weights have equal totals and hence admit a nonnegative coupling $c_{jst}$ satisfying $\sum_t c_{jst}=a_{js}$ and $\sum_s c_{jst}=b_{jt}$. For example, the product coupling divided by the common total suffices when that total is positive. Equation~\eqref{eq:Cspectral} becomes
\begin{equation}
 S\le\sum_{j,s,t}c_{jst}(\lambda_j P_s+\mu_j P_t).
 \label{eq:Ccoupling}
\end{equation}
This intermediate bound is also used in Appendix~D.

Let $C_{st}=\sum_j c_{jst}$ and $M=C+C^{\mathsf T}$. For each pattern $s$, $\sum_j(a_{js}+b_{js})=1$, because the block projectors sum to the identity, up to blocks of zero weight. Also $b_{js}=\sum_t c_{jts}$, so $\sum_t M_{st}=\sum_j(a_{js}+b_{js})=1$. Thus $M$ is symmetric and doubly stochastic.

Using $\lambda_j^2+\mu_j^2=8$, Cauchy--Schwarz gives $\lambda_j P_s+\mu_j P_t\le2\sqrt2\sqrt{P_s^2+P_t^2}$. Symmetrising~\eqref{eq:Ccoupling} consequently yields
\begin{equation}
 S\le\sqrt2\sum_{s,t}M_{st}\sqrt{P_s^2+P_t^2},
 \label{eq:Cdoubly}
\end{equation}
because $\sum_{s,t}C_{st}\sqrt{P_s^2+P_t^2}=\frac12\sum_{s,t}M_{st}\sqrt{P_s^2+P_t^2}$.

It remains to optimise the pairing. The objective is linear in $M$. By the Birkhoff--von Neumann theorem, every doubly stochastic matrix is a convex combination of permutation matrices, so the right-hand side of~\eqref{eq:Cdoubly} is bounded by its maximum over permutation matrices. The function $h(x,y)=\sqrt{x^2+y^2}$ satisfies
\[
 \frac{\partial^2 h}{\partial x\,\partial y}=-\frac{xy}{(x^2+y^2)^{3/2}}\le0
\]
for positive $x,y$. Hence, whenever $x_1\ge x_2$ and $y_1\ge y_2$,
\[
 h(x_1,y_1)+h(x_2,y_2)\le h(x_1,y_2)+h(x_2,y_1).
\]
Successively exchanging ordered partners therefore produces a reverse-order permutation without decreasing the objective. The result extends to zero probabilities by continuity. Since each unordered pair appears twice in the sum over $s$, the factor $\sqrt2$ together with this double counting gives~\eqref{eq:Cpairing}.
\end{proof}

\begin{proof}[Proof of Theorem~\ref{thm:exact}]
For an arbitrary source $\rho$, define the phase-error states $\rho_s=(Z^s\otimes I)\rho(Z^s\otimes I)$. Their uniform average is
\[
 2^{-n}\sum_s\rho_s=\sum_x|x\rangle\langle x|\otimes\langle x|\rho|x\rangle,
\]
which is separable: complete dephasing replaces Alice's state by the mixture of its computational-basis projections, and is entanglement breaking. Lemma~\ref{lem:pairing} therefore bounds the CHSH score by the reverse-order pairing of the error probabilities.

For identical independent phase flips, $P_s=p^{|s|}(1-p)^{n-|s|}$ decreases with $|s|$ when $p\le1/2$. Since $|\bar s|=n-|s|$, the complementary pairs $\{s,\bar s\}$ realise precisely this reverse ordering. Patterns of equal weight are interchangeable, and if two patterns have the same weight then so do their complements. Thus
\begin{equation}
 S\le2\sqrt2\sum_{\{s,\bar s\}}\sqrt{P_s^2+P_{\bar s}^2}.
 \label{eq:Cupper}
\end{equation}

To attain the bound, encode Alice's half of a maximally entangled pair using $|0_L\rangle=|+\rangle^{\otimes n}$ and $|1_L\rangle=|-\rangle^{\otimes n}$. The checks $X_1X_j$, $j=2,\ldots,n$, identify the complementary pair $\{s,\bar s\}$ without distinguishing the two logical codewords. They commute with the logical operators, and they take the same value on $s$ and on $\bar s$, because complementing the pattern multiplies the state by $Z^{\otimes n}$, which is a logical operator. Alice corrects the more probable member of the pair. The remaining logical error is either $I$ or $X_L=Z^{\otimes n}$, with conditional quantities
\[
 w_s=P_s+P_{\bar s},\qquad m_s=\frac{|P_s-P_{\bar s}|}{w_s}.
\]
Only pairs of positive weight need be considered; when $w_s=0$ one may set $m_s=0$.

After this correction, the logical correlations satisfy $\langle X_L\otimes X\rangle=1$ and $\langle Z_L\otimes Z\rangle=m_s$. Bob measures $B_0=X$ and $B_1=Z$, while Alice uses
\[
 A_0^{(s)}=\frac{X_L+m_s Z_L}{\sqrt{1+m_s^2}},
 \qquad
 A_1^{(s)}=\frac{X_L-m_s Z_L}{\sqrt{1+m_s^2}}.
\]
The conditional CHSH value is $2\sqrt{1+m_s^2}$. To see this, note that $B_0+B_1=X+Z$ and $B_0-B_1=X-Z$. The correlations $\langle X_L\otimes Z\rangle$ and $\langle Z_L\otimes X\rangle$ vanish on the corrected logical state, so the conditional value is $(2\langle X_L\otimes X\rangle+2m_s\langle Z_L\otimes Z\rangle)/\sqrt{1+m_s^2}=2\sqrt{1+m_s^2}$. If the branch sign is not corrected first and the logical $ZZ$ correlation equals $-m_s$, the same value is recovered by exchanging Alice's two observables. Averaging gives
\begin{align*}
 S&=2\sum_{\{s,\bar s\}}w_s\sqrt{1+m_s^2}\\
  &=2\sqrt2\sum_{\{s,\bar s\}}\sqrt{P_s^2+P_{\bar s}^2},
\end{align*}
which saturates~\eqref{eq:Cupper}. The equality follows from $w_s\sqrt{1+m_s^2}=\sqrt{w_s^2+(P_s-P_{\bar s})^2}=\sqrt2\sqrt{P_s^2+P_{\bar s}^2}$. Bob's measurements are independent of the syndrome, and no trial is discarded.

The same proof applies to independent non-identical phase-flip probabilities $p_i\in[0,1/2]$. Indeed, $P_s P_{\bar s}=\prod_i p_i(1-p_i)$ is independent of $s$. For strictly positive probabilities this implies $P_s\ge P_t\Rightarrow P_{\bar s}\le P_{\bar t}$, so complementation again realises reverse ordering. The boundary cases $p_i=0$ and $p_i=1/2$ follow by continuity. Together with achievability, this proves Theorem~\ref{thm:exact} and its extension to non-identical probabilities.
\end{proof}

The pairing bound does not require independence. Consider an arbitrary distribution $P$ of phase-error patterns and the channel $\mathcal{Z}_P(\rho)=\sum_s P_s Z^s\rho Z^s$. Lemma~\ref{lem:pairing} still applies because the uniform average of the error states is unchanged, and is therefore separable. Ordering the weights as $P_{(1)}\ge\cdots\ge P_{(2^n)}$ therefore gives $S^\star(P)\le2\sqrt2\sum_{i=1}^{2^{n-1}}\sqrt{P_{(i)}^2+P_{(2^n+1-i)}^2}$.

For any nonzero $u\in\{0,1\}^n$, the translation encoding $|0_L\rangle=|0^n\rangle_X$ and $|1_L\rangle=|u\rangle_X$ pairs the error patterns $s$ and $s\oplus u$. The displayed states are $X$-basis product states, with $|0\rangle_X=|+\rangle$ and $|1\rangle_X=|-\rangle$. For $u=\mathbf{1}$ this is the phase-flip repetition encoding. A physical phase pattern $s$ translates the $X$-basis labels, and this translation produces the pairs $\{s,s\oplus u\}$. The same conditional calculation as in the proof of Theorem~\ref{thm:exact} attains
\[
 S_u(P)=2\sqrt2\sum_{\{s,s\oplus u\}}\sqrt{P_s^2+P_{s\oplus u}^2}.
\]
Consequently, the pairing bound is tight whenever such a translation realises a reverse-order matching of the multiset $\{P_s\}$. Independent phase flips are included, by taking $u=\mathbf{1}$.

For $n=2$, there are four patterns, and every perfect matching of the four binary strings is induced by one of the three nonzero translations. The reverse-order matching pairs the largest probability with the smallest, and the two intermediate probabilities with each other, and it is therefore induced by a translation. Writing the ordered probabilities as $a\ge b\ge c\ge d$, we therefore obtain
\begin{equation}
 S_2^\star(P)=2\sqrt2\Bigl(\sqrt{a^2+d^2}+\sqrt{b^2+c^2}\Bigr),
 \label{eq:corrS2}
\end{equation}
with ordered weights $P_{(1)}=a$, $P_{(2)}=b$, $P_{(3)}=c$ and $P_{(4)}=d$. The counting argument of Theorem~\ref{thm:fidelity-supp} and the recovered-qubit bound of Theorem~\ref{thm:memchsh-supp} depend only on the uniform separability constraint and the ordered pattern probabilities. The reverse-paired encoding with maximum-likelihood recovery attains both bounds, giving
\begin{align*}
 F_2^\star(P)&=a+b,\\
 S_{\mathrm{mem}}^\star(2,P)&=2\sqrt{1+\bigl[2(a+b)-1\bigr]^2}.
\end{align*}
The fidelity bound holds because the uniform average is entanglement breaking and the entanglement-fidelity contributions of the patterns sum to at most $2^{n-1}=2$, so the largest weighted sum is the sum of the two largest pattern probabilities.

When both pairs have positive weight, their conditional biases are $m_1=(a-d)/(a+d)$ and $m_2=(b-c)/(b+c)$. They coincide if and only if $ac=bd$. Strict convexity of $m\mapsto\sqrt{1+m^2}$ gives a strict separation between $S_2^\star(P)$ and $S_{\mathrm{mem}}^\star(2,P)$ precisely when $m_1\neq m_2$, or equivalently $ac\neq bd$. If only one pair has positive weight, the two optima coincide. For $n$ qubits, the translation encoding attains the reverse-order bound when that translation realises a reverse-order matching of the pattern probabilities.

We finally extract the small-noise behaviour of the one-sided optimum and show that every additional qubit strictly improves it. Define $d(u,v)=u+v-\sqrt{u^2+v^2}$. For identical phase flips, Theorem~\ref{thm:exact} gives
\begin{equation}
 2\sqrt2-S_n^\star(p)=2\sqrt2\sum_{\{s,\bar s\}}d(P_s,P_{\bar s}),
 \label{eq:Closs}
\end{equation}
because $\sum_{\{s,\bar s\}}(P_s+P_{\bar s})=1$. For probabilities $u\ge v>0$, rationalising the difference gives $d(u,v)=2uv/(u+v+\sqrt{u^2+v^2})$. For $v/u\to0$, $d(u,v)=v+O(v^2/u)$, whereas $d(u,u)=(2-\sqrt2)u$.

For odd blocklength $n=2r-1$, the leading contribution comes from pairs of weights $r-1$ and $r$. Write $k=\min(|s|,n-|s|)$. There are $\binom{2r-1}{r}$ such pairs, because each pair contains exactly one pattern of weight $r$. For each of them the larger pattern probability is of order $p^{r-1}$ and the smaller is $p^r+O(p^{r+1})$, so the pair contributes $p^r+O(p^{r+1})$. If $k\le r-2$, the smaller probability belongs to weight $n-k\ge r+1$ and is $O(p^{r+1})$. Hence
\begin{equation}
 2\sqrt2-S_{2r-1}^\star(p)=2\sqrt2\binom{2r-1}{r}p^r+O(p^{r+1}).
 \label{eq:Codd}
\end{equation}
At the same odd code length, this coefficient is half the two-sided coefficient in Appendix~B, because only Alice's laboratory is noisy. The two-sided coefficient at odd length $n=2r-1$ is $4\sqrt2\binom{2r-1}{r}$.

For even blocklength $n=2r$, only the middle-weight pairs contribute at leading order. A middle pair consists of two distinct patterns of weight $r$, each of probability $P=p^r(1-p)^r$, and each contributes $(2-\sqrt2)P$. There are $\frac12\binom{2r}{r}=\binom{2r-1}{r}$ such pairs. Every non-middle pair has smaller weight at most $r-1$, so its smaller probability has weight at least $r+1$ and contributes $O(p^{r+1})$. Therefore
\begin{equation}
\begin{aligned}
 2\sqrt2-S_{2r}^\star(p)
 &=2\sqrt2(2-\sqrt2)\binom{2r-1}{r}p^r\\
 &\quad+O(p^{r+1}).
\end{aligned}
 \label{eq:Ceven}
\end{equation}
Since $2\sqrt2(2-\sqrt2)=4(\sqrt2-1)$, this is also $2(\sqrt2-1)\binom{2r}{r}p^r+O(p^{r+1})$. Combining~\eqref{eq:Codd} and~\eqref{eq:Ceven},
\[
 \lim_{p\downarrow0}\frac{2\sqrt2-S_{2r}^\star(p)}{2\sqrt2-S_{2r-1}^\star(p)}=2-\sqrt2.
\]
Thus every odd-to-even increase reduces the leading deficit by the same relative amount $\sqrt2-1\simeq41.4\%$.

The improvement is strict not only asymptotically but for every $0<p<1/2$. Indeed, a complementary pair $\{s,\bar s\}$ of $n$-bit patterns produces two complementary pairs of $(n+1)$-bit patterns, $\{s0,\bar s1\}$ and $\{s1,\bar s0\}$, and every complementary pair on $n+1$ bits arises once in this way. A complementary pair with probabilities $(u,v)$ at blocklength $n$ therefore splits into two pairs at blocklength $n+1$, contributing Euclidean norms of the vectors $\bigl((1-p)u,\,pv\bigr)$ and $\bigl(pu,\,(1-p)v\bigr)$. Their sum is $(u,v)$, and they are nonparallel for $u,v>0$ and $0<p<1/2$, because $(1-p)/p\neq p/(1-p)$. The strict triangle inequality therefore gives
\[
 \sqrt{(1-p)^2u^2+p^2v^2}+\sqrt{p^2u^2+(1-p)^2v^2}>\sqrt{u^2+v^2}.
\]
For identical phase flips with $0<p<1/2$, every pattern probability is positive. Summing over complementary pairs proves $S_{n+1}^\star(p)>S_n^\star(p)$.

\setcounter{equation}{0}%
\makeatletter\def\theequation@prefix{D}\makeatother%
\makeatletter
\renewcommand{\theHequation}{D.\arabic{equation}}%
\makeatother

\section{Appendix D: Quantum recovery and classical memory}
\label{app:memory}

This appendix compares three architectures available to Alice after the noise: recovery to a single logical qubit, recovery to a qubit accompanied by a bounded classical record, and unrestricted collective measurements. In the first two architectures the recovery is performed before the Bell input arrives. We determine the exact optimum in each case. The comparison begins with the best achievable quantum memory, because the recovered-qubit CHSH score is determined by the optimal entanglement fidelity of one logical qubit.

The same uniform dephasing argument used in Appendix~C gives a direct finite-blocklength bound on its entanglement fidelity; see also Tomamichel, Berta and Renes~\cite{Tomamichel2016}. The entanglement fidelity of a qubit channel $\Lambda$ is the overlap of $(\Lambda\otimes\mathrm{id})(|\Phi^+\rangle\langle\Phi^+|)$ with $|\Phi^+\rangle\langle\Phi^+|$. It measures how well the channel preserves entanglement with a reference qubit.

\begin{theorem}[Optimal entanglement fidelity]
\label{thm:fidelity-supp}
For $0\le p\le1/2$, the largest entanglement fidelity of one logical qubit through $n$ independent phase flips is
\begin{equation}
\begin{aligned}
 F_n^\star(p)&=\sum_{k=0}^{\lfloor(n-1)/2\rfloor}\binom nk p^k(1-p)^{n-k}\\
 &\quad+\mathbf 1_{n\,\mathrm{even}}\tfrac12\binom{n}{n/2}p^{n/2}(1-p)^{n/2}.
\end{aligned}
\end{equation}
The second term is included only for even $n$. In particular $F_1^\star(p)=F_2^\star(p)=1-p$. The optimum is attained by repetition encoding and majority recovery. Moreover, $F_{2r}^\star(p)=F_{2r-1}^\star(p)$ for every $r\ge1$.
\end{theorem}

\begin{proof}
Let $\mathcal{E}$ and $\mathcal{R}$ be arbitrary encoding and recovery channels. For each phase pattern $s$, let $f_s$ be the entanglement-fidelity contribution of the corresponding branch, so that the entanglement fidelity is $\sum_s P_s f_s$ with $0\le f_s\le1$. Uniform averaging over $s$ gives complete dephasing between encoding and recovery. The resulting channel is entanglement breaking, and hence has entanglement fidelity at most $1/2$: an entanglement-breaking channel produces a separable state with the reference, and a separable two-qubit state has overlap at most $1/2$ with $|\Phi^+\rangle$. Therefore $\sum_s f_s\le2^{n-1}$.

The largest possible weighted sum under $0\le f_s\le1$ and $\sum_s f_s\le2^{n-1}$ is obtained by placing weight one on the patterns of largest probability, until the total weight reaches $2^{n-1}$. For $p\le1/2$, these are the patterns of lowest Hamming weight. If $n$ is odd, the patterns of weight at most $(n-1)/2$ are exactly $2^{n-1}$ patterns. If $n$ is even, the patterns of weight less than $n/2$ number fewer than $2^{n-1}$, and the remaining weight is half of the middle-weight patterns. This gives the displayed formula.

The phase-flip repetition code with majority recovery attains the bound. Majority recovery corrects every pattern of weight less than $n/2$. When $n$ is even, a middle-weight syndrome is a tie, and a random decision succeeds with probability $1/2$. The resulting entanglement fidelity is exactly the displayed sum. In particular, for $n=1$, $F_1^\star(p)=1-p$. For $n=2$, the formula gives $(1-p)^2+\frac12\cdot2p(1-p)=1-p$.

To establish the odd-to-even identity, let $r\ge1$ and $K\sim\operatorname{Bin}(2r-1,p)$. For the odd blocklength $2r-1$, the formula gives $F_{2r-1}^\star(p)=\Pr(K\le r-1)$. Appending one additional noisy qubit changes majority decoding only when $K=r-1$ and the new qubit flips, or when $K=r$ and the new qubit does not flip. Resolving ties uniformly,
\begin{align*}
 F_{2r}^\star(p)-F_{2r-1}^\star(p)
 &=-\frac p2\Pr(K=r-1)\\&\quad+\frac{1-p}{2}\Pr(K=r)=0,
\end{align*}
where the last equality follows from $p\Pr(K=r-1)=(1-p)\Pr(K=r)$, by $\binom{2r-1}{r-1}=\binom{2r-1}{r}$.
\end{proof}

We next determine the largest CHSH score obtainable when Alice retains only one recovered qubit. The initial source is now arbitrary, rather than necessarily an encoding of half a maximally entangled pair.

The fully entangled fraction of a two-qubit state $\rho$ is
\begin{equation}
 F_{\mathrm{ent}}(\rho)=\max_{U\in U(2)}\langle\Phi^+|(U\otimes I)\rho(U^\dagger\otimes I)|\Phi^+\rangle,
 \label{eq:fent}
\end{equation}
where $|\Phi^+\rangle=(|00\rangle+|11\rangle)/\sqrt2$. A unitary on Bob can be moved onto Alice, because $(I\otimes V)|\Phi^+\rangle=(V^{\mathsf T}\otimes I)|\Phi^+\rangle$, so this maximum equals the maximum overlap with a maximally entangled state over local unitaries on both sides. The correlation matrix of a two-qubit state is the real $3\times3$ matrix $T_{ij}=\operatorname{Tr}\bigl(\rho\,\sigma_i\otimes\sigma_j\bigr)$. Its singular values are the correlations in locally chosen Pauli directions.

\begin{lemma}
\label{lem:twostate-supp}
For any two-qubit state, if $s_1\ge s_2\ge s_3$ are the singular values of the correlation matrix, then $s_1+s_2\le2F_{\mathrm{ent}}$.
\end{lemma}
\begin{proof}
Choose orthogonal local Pauli directions such that the corresponding products $O_1=\sigma_{a_1}\otimes\sigma_{b_1}$ and $O_2=\sigma_{a_2}\otimes\sigma_{b_2}$ have expectations $s_1$ and $s_2$. Orthogonal Pauli operators anticommute, so $O_1$ and $O_2$ commute: the two anticommutations, one on each side, produce two minus signs. Their common $+1,+1$ eigenspace is the range of a rank-one projector $\Phi$ onto a maximally entangled state. On the four joint eigenspaces, $O_1+O_2$ takes the values $2$, $0$, $0$ and $-2$, and therefore $O_1+O_2\preceq2\Phi$. Taking the expectation value gives $s_1+s_2\le2\operatorname{Tr}(\Phi\rho)\le2F_{\mathrm{ent}}(\rho)$.
\end{proof}

\begin{theorem}[Optimal recovered-qubit CHSH score]
\label{thm:memchsh-supp}
\label{thm:arbitrary-supp}
For $0\le p\le1/2$, the largest CHSH value, optimised over arbitrary initial sources shared between Alice's $n$ noisy qubits and Bob's noiseless finite-dimensional system, when Alice recovers one qubit independently of the later Bell input and without retained side information, is
\[
 S_{\mathrm{mem}}^\star(n,p)=2\sqrt{1+\bigl(2F_n^\star(p)-1\bigr)^2}.
\]
The right-hand side is at least $2$ because $F_n^\star(p)\ge1/2$.
\end{theorem}

\begin{proof}
It suffices to consider a qubit on Bob's side. Indeed, after a projective dilation, Jordan's lemma decomposes Bob's observables into blocks of dimension at most two, each invariant under both of his observables. Their probabilities are fixed by Bob's reduced state and are independent of Alice's error pattern and recovery, since these operations are trace preserving. The total score is an average of the block scores. Conditioned on a two-dimensional block, Bob holds a qubit. A one-dimensional block contributes a CHSH value at most $2$, which does not exceed $S_{\mathrm{mem}}^\star(n,p)$ because $F_n^\star(p)\ge1/2$.

Let $\rho$ be an arbitrary initial state, and let $\mathcal{R}$ be Alice's recovery from her $n$ noisy qubits to one qubit. Write $\tau_s=(\mathcal{R}\otimes\mathrm{id})\bigl[(Z^s\otimes I)\rho(Z^s\otimes I)\bigr]$ for the recovered branch of phase-error pattern $s$, so that the recovered state is $\tau=\sum_s P_s\tau_s$. Its optimal CHSH value is $\max\{2,\,2\sqrt{s_1^2+s_2^2}\}$, where $s_1\ge s_2\ge s_3$ are the singular values of its correlation matrix~\cite{Horodecki1995}. For any maximally entangled projector $\Phi$, set $f_s=\operatorname{Tr}(\Phi\tau_s)$, so that $0\le f_s\le1$. As in Theorem~\ref{thm:fidelity-supp}, uniform averaging over the error patterns gives a separable state, so $\sum_s f_s\le2^{n-1}$. The same counting argument therefore yields $F_{\mathrm{ent}}(\tau)\le F_n^\star(p)$. By Lemma~\ref{lem:twostate-supp}, $s_1+s_2\le2F_n^\star(p)$.

For $0\le s_2\le s_1\le1$ and $F\ge1/2$, the constraint $s_1+s_2\le2F$ implies $s_1^2+s_2^2\le1+(2F-1)^2$. Indeed, if $s_1+s_2\le1$, then $s_1^2+s_2^2\le(s_1+s_2)^2\le1\le1+(2F-1)^2$. If $1\le s_1+s_2\le2F$, the convex quadratic $s_1^2+s_2^2$ on this region is maximised at an extreme point, and the extreme point with the largest value is $s_1=1$, $s_2=2F-1$, which is feasible because $F\le1$ and $2F-1\le1$. The two-qubit CHSH criterion consequently gives
\[
 \max\{2,2\sqrt{s_1^2+s_2^2}\}
 \le2\sqrt{1+\bigl(2F_n^\star(p)-1\bigr)^2}.
\]

Repetition encoding followed by majority recovery produces a mixture of the ideal logical Bell state and the state obtained from it by a logical flip, with probabilities $F_n^\star(p)$ and $1-F_n^\star(p)$. Its two largest correlation singular values are $1$ and $2F_n^\star(p)-1$, so it attains the same CHSH value. This source is included among the arbitrary initial sources, so the bound is the optimum.
\end{proof}

\begin{theorem}[Optimal worst-case memory error]
\label{thm:Qnstar}
For $0\le p\le1/2$, the optimal worst-case memory error through $n$ independent phase flips equals the optimal entanglement infidelity,
\[
 Q_n^\star(p)
 :=
 \inf_{\mathcal{E},\mathcal{R}}
 \tfrac12
 \bigl\|
 \mathcal{R}\circ\mathcal{Z}_p^{\otimes n}\circ\mathcal{E}-\mathrm{id}
 \bigr\|_\diamond
 =
 1-F_n^\star(p).
\]
Here $\mathcal{Z}_p(\tau)=(1-p)\tau+p\,Z\tau Z$ denotes a single-qubit phase-flip channel, as distinct from the depolarising channel $\mathcal{D}_p$ of the main text. The diamond norm measures the worst-case distinguishability of two channels, including when they act on part of an entangled state. In particular $Q_2^\star(p)=Q_1^\star(p)=p$.
\end{theorem}

\begin{proof}
For any qubit channel $\Lambda$, let $\Phi=|\Phi^+\rangle\langle\Phi^+|$. Testing the diamond norm on $\Phi$ gives
\begin{align*}
 \tfrac12\|\Lambda-\mathrm{id}\|_\diamond
 &\ge\tfrac12\|(\Lambda\otimes\mathrm{id})(\Phi)-\Phi\|_1\\
 &\ge1-F_e(\Lambda),
\end{align*}
where the second inequality follows by measuring $\{\Phi,I-\Phi\}$: the resulting classical distributions have total variation distance $1-F_e(\Lambda)$, which cannot exceed the trace distance of the two states, and $\operatorname{Tr}(\Phi\,\Phi)=1$, so $\tfrac12\|(\Lambda\otimes\mathrm{id})(\Phi)-\Phi\|_1\ge1-F_e(\Lambda)$. Optimising over encoding and recovery therefore gives $Q_n^\star(p)\ge1-F_n^\star(p)$.

Conversely, majority recovery of the repetition code produces the logical channel
\[
 \Lambda_n(\tau)=(1-q)\tau+qX\tau X,
 \qquad q=1-F_n^\star(p).
\]
The triangle inequality yields $\tfrac12\|\Lambda_n-\mathrm{id}\|_\diamond\le q$, because $\Lambda_n-\mathrm{id}=q\bigl(X(\cdot)X-\mathrm{id}\bigr)$ and $\tfrac12\|X(\cdot)X-\mathrm{id}\|_\diamond\le1$. For the matching lower bound, apply $\Lambda_n$ to a pure state $|\psi\rangle$ orthogonal to $X|\psi\rangle$, for instance $|\psi\rangle=|0\rangle$; the output is a mixture of two orthogonal pure states with weights $1-q$ and $q$, and the trace norm of the difference from the input is $2q$, so the trace distance is $q$. Hence $\tfrac12\|\Lambda_n-\mathrm{id}\|_\diamond=q$, so $Q_n^\star(p)\le q=1-F_n^\star(p)$. Combined with the lower bound, $Q_n^\star(p)=1-F_n^\star(p)$. The identities $F_1^\star=F_2^\star=1-p$ then give $Q_1^\star=Q_2^\star=p$.
\end{proof}

Theorems~\ref{thm:fidelity-supp}, \ref{thm:memchsh-supp} and~\ref{thm:Qnstar} imply that increasing the blocklength from $2r-1$ to $2r$ improves neither the optimal entanglement fidelity, the worst-case memory error, nor the recovered-qubit CHSH score: $Q_{2r}^\star(p)=Q_{2r-1}^\star(p)$ and $S_{\mathrm{mem}}^\star(2r,p)=S_{\mathrm{mem}}^\star(2r-1,p)$. By contrast, Appendix~C shows that the unrestricted CHSH score increases strictly, $S_{2r}^\star(p)>S_{2r-1}^\star(p)$ for $0<p<1/2$, with the ratio of the leading deficits tending to $2-\sqrt2$ as $p\to0$. At each odd-to-even step, the additional qubit therefore reduces the leading CHSH loss by the relative amount $1-(2-\sqrt2)=\sqrt2-1\simeq41.4\%$.

The distinction between the two CHSH optima can be expressed entirely in terms of syndrome reliability. Let $m$ be the random variable taking the conditional bias $m_s$ with probability $w_s$, as defined in Eq.~\eqref{eq:syndromebias}. Majority recovery succeeds conditionally with probability $(1+m_s)/2$, including ties, so $\mathbb{E}m=2F_n^\star(p)-1$. Writing $f(m)=\sqrt{1+m^2}$, the two optima become
\begin{equation}
\begin{aligned}
 S_n^\star(p)&=2\mathbb{E}f(m),\\
 S_{\mathrm{mem}}^\star(n,p)&=2f(\mathbb{E}m).
\end{aligned}
\end{equation}
The first identity holds because the direct optimum equals the syndrome-aware repetition score: Theorem~\ref{thm:exact} gives the direct optimum, and the repetition encoding with syndrome-dependent measurements attains it, each syndrome contributing the conditional value $2\sqrt{1+m_s^2}$. Since $f$ is strictly convex, retaining the syndrome strictly improves the score whenever its conditional bias is nonconstant. This occurs for every $n\ge2$ and $0<p<1/2$. The class of the zero pattern has bias $[(1-p)^n-p^n]/[(1-p)^n+p^n]>0$. If $n$ is even, a middle-weight class has bias $0$. If $n$ is odd and $n\ge3$, the class of weight $(n-1)/2$ has bias $1-2p$, which is strictly smaller than the bias of the zero class.

If the recovery may also return the classical label $\{s,\bar s\}$, the same score is attained. Measuring the repetition-code comparisons, correcting the more probable member of the pair and decoding to one qubit does not depend on the later Bell input, and retaining the label allows the syndrome-dependent measurements that attain the direct optimum. Conversely, any such flagged recovery followed by a Bell measurement is an allowed direct strategy, so it cannot exceed the direct optimum. The strict separation therefore concerns compression to one qubit alone, not a recovery that also returns the local error record.

More quantitatively, $f''(m)=(1+m^2)^{-3/2}$, so $1/(2\sqrt2)\le f''(m)\le1$ for $0\le m\le1$. Taylor expansion with Lagrange remainder therefore yields
\begin{equation}
 \frac{\operatorname{Var}(m)}{2\sqrt2}
 \le
 S_n^\star(p)-S_{\mathrm{mem}}^\star(n,p)
 \le
 \operatorname{Var}(m)
 \label{eq:varbound}
\end{equation}
on that interval. Indeed, the Jensen gap $\mathbb{E}f(m)-f(\mathbb{E}m)$ lies between $\frac12(\min f'')\operatorname{Var}(m)$ and $\frac12(\max f'')\operatorname{Var}(m)$, and multiplying by $2$ gives the displayed bounds. Thus the advantage is controlled by the variability of the reliability, rather than its average alone.

How much of the syndrome information must Alice retain? Suppose that, before receiving her CHSH input, she may apply an arbitrary quantum instrument returning one qubit and a classical flag with at most $L$ values. A quantum instrument here is a collection of completely positive trace-nonincreasing maps, one for each value of a classical flag, whose sum is trace preserving. The flag may subsequently determine her measurement, but is not communicated to Bob. The instrument need not identify or explicitly compress a syndrome.

For identical independent phase flips, the conditional bias depends only on the reliability level $k=\min\{|s|,n-|s|\}$, with $k=0,\ldots,\lfloor n/2\rfloor$. Write $w_k$ for the total probability of level $k$ and $m_k$ for its bias. For $0<p<1/2$,
\begin{equation}
\begin{aligned}
 m_k&=\frac{(1-p)^{n-k}p^k-(1-p)^k p^{n-k}}{(1-p)^{n-k}p^k+(1-p)^k p^{n-k}}\\
 &=\tanh\Bigl(\tfrac12(n-2k)\log\frac{1-p}{p}\Bigr),
\end{aligned}
\end{equation}
which decreases strictly with $k$, with $0\le m_k\le1$.

\begin{theorem}[Optimal CHSH score with bounded classical memory]
\label{thm:register-supp}
Fix $n\ge1$, $0<p<1/2$ and an integer $L\ge1$. Alice may apply an arbitrary instrument that returns one qubit together with a classical flag taking at most $L$ values, independently of the later Bell input, and may then measure that qubit with flag-dependent observables. Let $S_{n,L}^\star(p)$ be the resulting optimal CHSH value against a noiseless finite-dimensional Bob.

Then
\begin{equation}
\begin{aligned}
 S_{n,L}^\star(p)
 &=
 2\max_{\mathcal{P}}
 \sum_{C\in\mathcal{P}}
 \sqrt{W_C^2+M_C^2},\\
 W_C&=\sum_{k\in C}w_k,\qquad
 M_C=\sum_{k\in C}w_k m_k,
\end{aligned}
\label{eq:tradeoffSupp}
\end{equation}
where $\mathcal{P}$ runs over partitions of the reliability levels into at most $L$ groups. An optimal partition may be chosen so that every group consists of consecutive reliability levels.

The value~\eqref{eq:tradeoffSupp} is attained by the phase-flip repetition encoding: Alice identifies the complementary pair $\{s,\bar s\}$, corrects its more probable member, retains only the group containing the reliability level of the pair, and measures the recovered qubit at the angle matched to the average reliability $M_C/W_C$ of that group, while Bob uses the fixed measurements $B_0=X$ and $B_1=Z$.

Moreover, $S_{n,L+1}^\star(p)>S_{n,L}^\star(p)$ whenever $L<\lfloor n/2\rfloor+1$. The case $L=1$ is the recovered-qubit optimum, $S_{n,1}^\star(p)=S_{\mathrm{mem}}^\star(n,p)$, and
\[
 S_{n,L}^\star(p)=S_n^\star(p)
 \quad\Longleftrightarrow\quad
 L\ge\left\lfloor\frac n2\right\rfloor+1.
\]
In particular the unrestricted optimum is attainable with at most $\lceil\log_2(\lfloor n/2\rfloor+1)\rceil$ classical bits.
\end{theorem}

\begin{proof}
We first show how a partition of the reliability levels gives an achievable strategy. Let $k(s)=\min\{|s|,n-|s|\}$ and $d_n=\lfloor n/2\rfloor+1$.

Alice uses the repetition encoding, identifies the complementary error pair $\{s,\bar s\}$ from the comparisons $X_iX_{i+1}$, and corrects its more probable member. She retains only the group $C$ containing the reliability level. Conditional on a pair of level $k$, the recovered logical correlations are $\langle X_L\otimes X\rangle=1$ and $\langle Z_L\otimes Z\rangle=m_k$. With $\bar m_C=M_C/W_C$, she measures $A_0^{(C)}=(X_L+\bar m_C Z_L)/\sqrt{1+\bar m_C^2}$ and $A_1^{(C)}=(X_L-\bar m_C Z_L)/\sqrt{1+\bar m_C^2}$, while Bob measures $B_0=X$ and $B_1=Z$. A pair of level $k$ then contributes the CHSH value $2(1+\bar m_C m_k)/\sqrt{1+\bar m_C^2}$, so the group contributes
\[
\begin{aligned}
 &\sum_{k\in C}w_k\,\frac{2(1+\bar m_C m_k)}{\sqrt{1+\bar m_C^2}}\\
 &\qquad=\frac{2(W_C+\bar m_C M_C)}{\sqrt{1+\bar m_C^2}}
 =2\sqrt{W_C^2+M_C^2}.
\end{aligned}
\]
Maximising over partitions proves achievability of~\eqref{eq:tradeoffSupp}.

We next show that an arbitrary instrument cannot do better. The key restriction is that each classical flag allows only one pair of qubit observables, and hence only one CHSH spectral pair.

As in Theorem~\ref{thm:memchsh-supp}, Bob's binary measurements may be taken projective by a local dilation, and Jordan's lemma reduces Bob's system to blocks of dimension at most two. Alice's noise and instrument are trace preserving, so the probability of each Bob block is independent of the phase-error pattern, and the score is the average of the conditional block scores. It is therefore enough to bound strategies in which Bob holds one qubit; a one-dimensional Bob block gives a CHSH value at most $2$, which does not exceed the right-hand side of~\eqref{eq:tradeoffSupp}.

The recorded flag is classical, so its values may be stored in orthogonal states of a register. Alice's output is then a direct sum of at most $L$ qubit sectors, one for each recorded flag. Her observables are block diagonal in these sectors and may be taken projective within each sector, by extremality of the Hermitian contractions on $\mathbb{C}^2$, including the deterministic observables $\pm I_2$. Composing the instrument with these measurements gives one CHSH strategy with a single Bell operator $B$.

Let $\rho_s$ denote the output of the instrument after the physical error pattern $s$, including the recorded flag. The score is $\sum_s P_s\operatorname{Tr}(B\rho_s)$. The uniform average of these states remains separable, since the instrument acts locally after complete dephasing. The operator $B$ is block diagonal in the products of Alice's flag sectors with Bob's qubit. If Alice's observables on the sector of flag $j$ do not commute, the sector Bell operator has eigenvalues $\lambda_j,\mu_j,-\mu_j,-\lambda_j$ with $\lambda_j\ge\mu_j\ge0$ and $\lambda_j^2+\mu_j^2=8$. If Alice's observables commute, or the sector is one-dimensional, the sector contributes at most $2$, and we set $\lambda_j=\mu_j=2$. Each flag thus contributes at most one spectral pair. The hypotheses of the argument leading to Eq.~\eqref{eq:Ccoupling} are therefore satisfied, with the blocks indexed by the recorded flags: the uniform average is separable, and each block has the spectral form used there. We may therefore apply that coupling inequality:
\begin{equation}
 S\le\sum_{j,s,t}c_{jst}(\lambda_j P_s+\mu_j P_t).
 \label{eq:precoupling}
\end{equation}
Here $j$ runs over the flags, and $M_{st}=\sum_j(c_{jst}+c_{jts})$ is doubly stochastic, because the flag sectors sum to the identity.

Unlike the unrestricted pairing bound, we must retain the spectral pair associated with each flag. Define $h(x,y)=\max_j\{\lambda_j x+\mu_j y,\ \mu_j x+\lambda_j y\}$ for $x,y\ge0$, with $j$ running over the flags. The second term allows the two spectral weights to be exchanged between the two patterns. Then $\lambda_j P_s+\mu_j P_t\le h(P_s,P_t)$, so~\eqref{eq:precoupling} gives $S\le\sum_{s,t}C_{st}h(P_s,P_t)$ with $C_{st}=\sum_j c_{jst}$. Since $h$ is symmetric,
\begin{equation}
 S\le\frac12\sum_{s,t}M_{st}\,h(P_s,P_t),
 \qquad M=C+C^{\mathsf T}.
 \label{eq:hpairing}
\end{equation}

We claim that reverse-order pairing again maximises this expression. Each spectral pair has the form $\lambda_j=2(\cos\theta_j+\sin\theta_j)$, $\mu_j=2(\cos\theta_j-\sin\theta_j)$ for some $\theta_j\in[0,\pi/4]$, with $\theta_j=0$ for a commuting or one-dimensional sector. Hence $h(x,y)=2\max_j[(x+y)\cos\theta_j+|x-y|\sin\theta_j]$. The function $h$ is convex, as a maximum of linear functions, and positively homogeneous, so $h(x,y)=y\,\varphi(x/y)$ for $y>0$, with $\varphi(t)=h(t,1)$ convex. Where $\varphi$ is differentiable, $\partial_x h(x,y)=\varphi'(x/y)$, which is nonincreasing in $y$ because $\varphi'$ is nondecreasing; integration gives the same comparison elsewhere. Thus $h$ has decreasing differences:
\[
 h(x_1,y_1)+h(x_2,y_2)\le h(x_1,y_2)+h(x_2,y_1)
\]
whenever $x_1\ge x_2\ge0$ and $y_1\ge y_2\ge0$, with the boundary cases, including a vanishing argument, following by continuity. The objective in~\eqref{eq:hpairing} is linear in $M$, so by the Birkhoff--von Neumann theorem its maximum over doubly stochastic matrices is attained at a permutation matrix. If a permutation pairs two patterns in the same order, exchanging their partners does not decrease the objective, by the decreasing-differences property. Successive exchanges therefore reach a reverse-order pairing, and for identical phase flips with $p\le1/2$ complementation realises the reverse order. Hence $S\le\frac12\sum_s h(P_s,P_{\bar s})$.

Since $h(P_s,P_{\bar s})=2w_s\max_j(\cos\theta_j+m_s\sin\theta_j)$ and each pair appears twice, combining pairs of equal reliability gives
\begin{equation}
 S\le2\sum_k w_k\max_j\bigl(\cos\theta_j+m_k\sin\theta_j\bigr).
 \label{eq:anglebound}
\end{equation}
This bound has a direct interpretation: each flag supplies one measurement angle, and each reliability level contributes at most the value of its best available angle.

Assign every level to a maximising angle, and let $C_j$ be the resulting groups. Whatever the angle of that flag, the contribution of a nonempty group $C_j$ is at most $2\max_{\theta\in[0,\pi/4]}(W_{C_j}\cos\theta+M_{C_j}\sin\theta)$. Since $0\le M_C\le W_C$, this maximum is attained at $\tan\theta=M_C/W_C$ and equals $2\sqrt{W_C^2+M_C^2}$. The nonempty groups form a partition into at most $L$ sets, proving the upper bound in~\eqref{eq:tradeoffSupp}.

It remains to characterise the optimal partitions. For $g_j(m)=\cos\theta_j+m\sin\theta_j$ and $\theta_j>\theta_i$, the difference $g_j(m)-g_i(m)$ is affine and strictly increasing in $m$, and it vanishes at $m=\tan((\theta_i+\theta_j)/2)$. The larger angle is therefore preferable exactly at the higher reliabilities. Given an optimal assignment, order its angles increasingly; scanning the levels in order of increasing reliability, the assigned angle need never decrease, and ties may be broken in favour of the angle already in use. Since the $m_k$ are strictly ordered, the resulting optimal assignment groups consecutive reliability levels.

Finally, suppose $L<d_n$. Some group $C$ of an optimal partition contains at least two distinct reliability levels. Split it into two nonempty groups $A$ and $B$ with different average biases, by isolating its largest reliability: that level has reliability different from the average reliability of the remaining levels, because otherwise every level in the group would equal the group average. Then the vectors $(W_A,M_A)$ and $(W_B,M_B)$ are nonparallel, and the strict triangle inequality gives
\[
 \sqrt{W_C^2+M_C^2}<\sqrt{W_A^2+M_A^2}+\sqrt{W_B^2+M_B^2}.
\]
An additional flag therefore increases the optimum strictly, so $S_{n,L+1}^\star(p)>S_{n,L}^\star(p)$.

For $L=1$, the sole group has $W=1$ and $M=\mathbb{E}m=2F_n^\star(p)-1$, giving the recovered-qubit optimum. For $L\ge d_n$, singleton groups reproduce $2\sum_k w_k\sqrt{1+m_k^2}=S_n^\star(p)$, and no flagged strategy can exceed the direct optimum. Together with strict improvement at every intermediate step, this proves the remaining assertions.
\end{proof}

The upper bound applies to arbitrary instruments, not only to procedures that measure and compress the repetition-code syndrome. Multiple Kraus operators associated with the same recorded flag do not create additional measurement sectors: the later measurement acts only on the output qubit and the recorded flag. Ancillas absorbed into the instrument do not enlarge the classical flag alphabet; if they remain as an unrecorded quantum output they exit the one-qubit-plus-flag hypothesis. In particular, exact optimality requires and is achieved with $\lceil\log_2(\lfloor n/2\rfloor+1)\rceil$ classical bits in a fixed-length register.

Although the number of flags required for exact optimality grows with $n$, a short record already approximates the unrestricted optimum uniformly in the blocklength. The loss from compressing the record is controlled by the reliability left unresolved.

Let $J$ be any deterministic grouping of the reliability levels into at most $L$ flags. By Theorem~\ref{thm:register-supp}, the corresponding score is $2\mathbb{E}f(\mathbb{E}[m\mid J])$, where $f(m)=\sqrt{1+m^2}$, and $S_n^\star(p)=2\mathbb{E}f(m)$, so $S_n^\star(p)-S_{n,L}^\star(p)=2\min_J\mathbb{E}\bigl[f(m)-f(\mathbb{E}[m\mid J])\bigr]$. Define the minimum unresolved variance
\[
 V_{n,L}=\min_{J:\,|\operatorname{ran}J|\le L}\mathbb{E}\operatorname{Var}(m\mid J).
\]
Applying the curvature bound underlying Eq.~\eqref{eq:varbound} conditionally on $J$, and then averaging, gives
\[
 \frac{V_{n,L}}{2\sqrt2}
 \le
 S_n^\star(p)-S_{n,L}^\star(p)
 \le
 V_{n,L}.
\]
Indeed, conditionally on $J$, the conditional expectation of $m-\mathbb{E}[m\mid J]$ vanishes, and the same Taylor remainder bounded by the second derivative gives the conditional Jensen gap between $\frac14\operatorname{Var}(m\mid J)/\sqrt2$ and $\frac12\operatorname{Var}(m\mid J)$; multiplying by $2$ and minimising over $J$ gives the displayed comparison.

Partitioning $[0,1]$ into $L$ intervals of width $1/L$ and letting $J$ be the interval containing $m$ gives a valid flag assignment. A random variable supported on an interval of width $1/L$ has variance at most $1/(4L^2)$, and the optimal flag with at most $L$ values does at least as well as this grouping, so
\begin{equation}
 0\le S_n^\star(p)-S_{n,L}^\star(p)\le\frac{1}{4L^2},
 \label{eq:approxmemory}
\end{equation}
uniformly in $n$ and $p$. Any fixed additive accuracy is thus attainable with a number of flag values independent of the blocklength, although exact optimality requires $\lfloor n/2\rfloor+1$ values.

The geometry behind these results is simple. Associate with each reliability level $k$ the vector $\mathbf v_k=w_k(1,m_k)$. When the complete record is retained, the optimal Bell score is twice the sum of the lengths of these vectors. Combining several levels into one classical flag replaces the sum of their lengths by the length of their sum. The strict triangle inequality therefore explains both the loss from compression and the improvement obtained whenever an additional flag separates distinct reliabilities.

The separation between the unrestricted optimum and the recovered-qubit optimum survives when the blocklength grows and the phase-flip probability approaches $1/2$. Along the scaling $1-2p=a/\sqrt n$ with fixed $a>0$ and $n\to\infty$, a short central-limit argument identifies the two limits.

Let $p_n=\frac12\bigl(1-a/\sqrt n\bigr)$, and let $K_n\sim\operatorname{Bin}(n,p_n)$ denote the number of physical phase flips. Write $\eta=1-2p$, so $p=(1-\eta)/2$ and the scaling is $\eta=a/\sqrt n$. Then
\[
 Y_n=\frac{n-2K_n}{\sqrt n}\ \xrightarrow{\ \mathrm d\ }\ Y\sim\mathcal N(a,1),
\]
by the central limit theorem, since $\mathbb{E}Y_n=a$ and $\operatorname{Var}(Y_n)=4p_n(1-p_n)=1-\eta^2=1-a^2/n\longrightarrow1$.

The conditional reliability is $m_n=\tanh\bigl(\tfrac12|n-2K_n|\log((1-p_n)/p_n)\bigr)$. Using $\log((1-p)/p)=\log((1+\eta)/(1-\eta))=2\eta+O(\eta^3)$,
\[
 \frac{\sqrt n}{2}\log\frac{1-p_n}{p_n}=a+O(n^{-1}),
\]
so $\tfrac12|n-2K_n|\log((1-p_n)/p_n)=|Y_n|\,(a+O(n^{-1}))$. Since $|Y_n|$ is tight, the correction vanishes, and $m_n\Rightarrow|\tanh(aY)|$ in distribution. Since the relevant functions are bounded and continuous, Eq.~\eqref{eq:directmemory} gives
\[
 \lim_{n\to\infty}S_n^\star(p_n)=2\mathbb{E}\sqrt{1+\tanh^2(aY)}.
\]

Majority decoding errs when the minority pattern is selected. Majority recovery succeeds when $K_n<n/2$, that is, when $Y_n>0$, apart from ties, whose probability vanishes. Its success probability therefore tends to $\Pr(Y>0)=\Phi(a)$, where $\Phi$ is the standard normal distribution function, and its error probability tends to the Gaussian tail $\tfrac12\operatorname{erfc}(a/\sqrt2)$. Therefore
\[
 \lim_{n\to\infty}\bigl(2F_n^\star(p_n)-1\bigr)=2\Phi(a)-1=\operatorname{erf}(a/\sqrt2),
\]
and
\[
 \lim_{n\to\infty}S_{\mathrm{mem}}^\star(n,p_n)=2\sqrt{1+\operatorname{erf}^2(a/\sqrt2)}.
\]

The identity $\mathbb{E}|\tanh(aY)|=\operatorname{erf}(a/\sqrt2)$ holds because the average absolute conditional bias equals the decoded bias $2F_n^\star(p_n)-1$ along the same limit. More directly, conditional on a complementary pair of reliability $m$, majority decoding succeeds with probability $(1+m)/2$, including ties. Thus the decoded bias $2F_n^\star(p_n)-1$ is the average of the conditional biases. Since $|\tanh(aY)|$ is not almost surely constant for every $a>0$, strict convexity of $m\mapsto\sqrt{1+m^2}$ proves that the unrestricted limit is strictly larger than the recovered-qubit limit.

\end{document}